\RequirePackage{fix-cm}
\documentclass{article}
\makeatletter

\usepackage[verbose=true,letterpaper]{geometry}
\AtBeginDocument{
  \newgeometry{
    textheight=9in,
    textwidth=6.5in,
    top=1in,
    headheight=14pt,
    headsep=25pt,
    footskip=30pt
  }
}

\newcommand{\headeright}{A Preprint}
\newcommand{\undertitle}{A Preprint}
\newcommand{\shorttitle}{\@title}

\usepackage{fancyhdr}
\fancyheadoffset{0pt}
\def\keywordname{{\bfseries \emph{Keywords}}}%
\def\keywords#1{\par\addvspace\medskipamount{\rightskip=0pt plus1cm
\def\and{\ifhmode\unskip\nobreak\fi\ $\cdot$
}\noindent\keywordname\enspace\ignorespaces#1\par}}

\renewcommand{\normalsize}{%
  \@setfontsize\normalsize\@xpt\@xipt
  \abovedisplayskip      7\p@ \@plus 2\p@ \@minus 5\p@
  \abovedisplayshortskip \z@ \@plus 3\p@
  \belowdisplayskip      \abovedisplayskip
  \belowdisplayshortskip 4\p@ \@plus 3\p@ \@minus 3\p@
}
\normalsize
\renewcommand{\small}{%
  \@setfontsize\small\@ixpt\@xpt
  \abovedisplayskip      6\p@ \@plus 1.5\p@ \@minus 4\p@
  \abovedisplayshortskip \z@  \@plus 2\p@
  \belowdisplayskip      \abovedisplayskip
  \belowdisplayshortskip 3\p@ \@plus 2\p@   \@minus 2\p@
}
\renewcommand{\footnotesize}{\@setfontsize\footnotesize\@ixpt\@xpt}
\renewcommand{\scriptsize}{\@setfontsize\scriptsize\@viipt\@viiipt}
\renewcommand{\tiny}{\@setfontsize\tiny\@vipt\@viipt}
\renewcommand{\large}{\@setfontsize\large\@xiipt{14}}
\renewcommand{\Large}{\@setfontsize\Large\@xivpt{16}}
\renewcommand{\LARGE}{\@setfontsize\LARGE\@xviipt{20}}
\renewcommand{\huge}{\@setfontsize\huge\@xxpt{23}}
\renewcommand{\Huge}{\@setfontsize\Huge\@xxvpt{28}}

\providecommand{\section}{}
\renewcommand{\section}{%
  \@startsection{section}{1}{\z@}%
                {-2.0ex \@plus -0.5ex \@minus -0.2ex}%
                { 1.5ex \@plus  0.3ex \@minus  0.2ex}%
                {\large\bf\raggedright}%
}
\providecommand{\subsection}{}
\renewcommand{\subsection}{%
  \@startsection{subsection}{2}{\z@}%
                {-1.8ex \@plus -0.5ex \@minus -0.2ex}%
                { 0.8ex \@plus  0.2ex}%
                {\normalsize\bf\raggedright}%
}
\providecommand{\subsubsection}{}
\renewcommand{\subsubsection}{%
  \@startsection{subsubsection}{3}{\z@}%
                {-1.5ex \@plus -0.5ex \@minus -0.2ex}%
                { 0.5ex \@plus  0.2ex}%
                {\normalsize\bf\raggedright}%
}
\providecommand{\paragraph}{}
\renewcommand{\paragraph}{%
  \@startsection{paragraph}{4}{\z@}%
                {1.5ex \@plus 0.5ex \@minus 0.2ex}%
                {-1em}%
                {\normalsize\bf}%
}
\providecommand{\subparagraph}{}
\renewcommand{\subparagraph}{%
  \@startsection{subparagraph}{5}{\z@}%
                {1.5ex \@plus 0.5ex \@minus 0.2ex}%
                {-1em}%
                {\normalsize\bf}%
}

\newlength{\@abovecaptionskip}
\newlength{\@belowcaptionskip}

\renewcommand{\footnoterule}{\kern-3\p@ \hrule width 12pc \kern 2.6\p@}
\def\@listi  {\leftmargin\leftmargini}
\def\@listii {\leftmargin\leftmarginii
              \labelwidth\leftmarginii
              \advance\labelwidth-\labelsep
              \topsep  2\p@ \@plus 1\p@    \@minus 0.5\p@
              \parsep  1\p@ \@plus 0.5\p@ \@minus 0.5\p@
              \itemsep \parsep}
\def\@listiii{\leftmargin\leftmarginiii
              \labelwidth\leftmarginiii
              \advance\labelwidth-\labelsep
              \topsep    1\p@ \@plus 0.5\p@ \@minus 0.5\p@
              \parsep    \z@
              \partopsep 0.5\p@ \@plus 0\p@ \@minus 0.5\p@
              \itemsep \topsep}
\def\@listiv {\leftmargin\leftmarginiv
              \labelwidth\leftmarginiv
              \advance\labelwidth-\labelsep}
\def\@listv  {\leftmargin\leftmarginv
              \labelwidth\leftmarginv
              \advance\labelwidth-\labelsep}
\def\@listvi {\leftmargin\leftmarginvi
              \labelwidth\leftmarginvi
              \advance\labelwidth-\labelsep}

\providecommand{\maketitle}{}
\renewcommand{\maketitle}{%
  \par
  \begingroup
    \renewcommand{\thefootnote}{\fnsymbol{footnote}}
    \long\def\@makefntext##1{%
      \parindent 1em\noindent
      \hbox to 1.8em{\hss $\m@th ^{\@thefnmark}$}##1
    }
    \thispagestyle{empty}
    \@maketitle
    \@thanks
  \endgroup
  \let\maketitle\relax
  \let\thanks\relax
}

\newcommand{\@toptitlebar}{
  \hrule height 2\p@
  \vskip 0.25in
  \vskip -\parskip%
}
\newcommand{\@bottomtitlebar}{
  \vskip 0.29in
  \vskip -\parskip
  \hrule height 2\p@
  \vskip 0.09in%
}

\providecommand{\@maketitle}{}
\renewcommand{\@maketitle}{%
  \vbox{%
    \hsize\textwidth
    \linewidth\hsize
    \vskip 0.1in
    \@toptitlebar
    \centering
    {\LARGE\sc \@title\par}
    \@bottomtitlebar
    \textsc{\undertitle}\\
    \vskip 0.1in
    \def\And{%
      \end{tabular}\hfil\linebreak[0]\hfil%
      \begin{tabular}[t]{c}\bf\rule{\z@}{24\p@}\ignorespaces%
    }
    \def\AND{%
      \end{tabular}\hfil\linebreak[4]\hfil%
      \begin{tabular}[t]{c}\bf\rule{\z@}{24\p@}\ignorespaces%
    }
    \begin{tabular}[t]{c}\bf\rule{\z@}{24\p@}\@author\end{tabular}%
  \vskip 0.4in \@minus 0.1in \center{\@date}   \vskip 0.2in
  }
}

\newcommand{\ftype@noticebox}{8}
\newcommand{\@notice}{%
  \enlargethispage{2\baselineskip}%
  \@float{noticebox}[b]%
    \footnotesize\@noticestring%
  \end@float%
}

\renewenvironment{abstract}
{
  \centerline
  {\large \bfseries \scshape Abstract}
  \begin{quote}
}
{
  \end{quote}
}
\makeatother
\usepackage{etoolbox}
\makeatletter
\patchcmd{\@maketitle}{\vskip 0.4in \@minus 0.1in}{\vskip .1in}{}{}
\patchcmd{\@maketitle}{\vskip 0.2in}{\vskip .13in}{}{}
\patchcmd{\@maketitle}{\vskip 0.1in}{\vskip .025in}{}{}
\patchcmd{\@bottomtitlebar}{\vskip 0.29in}{\vskip .19in}{}{}
\makeatother
\usepackage[T1]{fontenc}
\usepackage[utf8]{inputenc}
\usepackage{amsmath,amssymb,mathtools,bm,amsthm}
\usepackage{microtype,booktabs,tabularx,array,enumitem,graphicx}
\usepackage{xcolor,tikz}
\usetikzlibrary{arrows.meta,positioning,calc,patterns,decorations.pathreplacing}
\definecolor{ink}{HTML}{182836}
\definecolor{accent}{HTML}{075961}
\definecolor{soft}{HTML}{E8F4F1}
\definecolor{ochre}{HTML}{A74423}
\colorlet{inkblue}{accent}
\usepackage[unicode=true,colorlinks=true,linkcolor=ink,citecolor=accent,urlcolor=accent,
 bookmarksnumbered=true,pdfauthor={Bowen Zhao},pdftitle={What Survives a Weak Limit?},
 pdfsubject={A survey and perspective on spin glasses, turbulent transport and large-N holography}]{hyperref}
\usepackage{bookmark}
\bookmarksetup{depth=2}
\renewcommand{\shorttitle}{\small\textsc{What survives a weak limit?}}
\renewcommand{\headeright}{Bowen Zhao}
\renewcommand{\undertitle}{Survey and Perspective}
\makeatletter
\renewcommand{\normalsize}{%
 \@setfontsize\normalsize{11}{13.6}%
 \abovedisplayskip 7pt plus 2pt minus 3pt%
 \belowdisplayskip\abovedisplayskip
 \abovedisplayshortskip 2pt plus 2pt%
 \belowdisplayshortskip 5pt plus 2pt minus 2pt%
 \let\@listi\@listI}
\renewcommand{\small}{\@setfontsize\small{10}{12}}
\renewcommand{\large}{\@setfontsize\large{13}{15.6}}
\makeatother
\normalsize
\setlist{topsep=.25em,itemsep=.18em,parsep=0pt,leftmargin=1.75em}
\numberwithin{equation}{section}
\fussy
\allowdisplaybreaks[1]
\newcommand{\arx}[1]{\href{https://arxiv.org/abs/#1}{arXiv:#1}}
\newcommand{\Tr}{\operatorname{Tr}}\newcommand{\Var}{\operatorname{Var}}\newcommand{\Cov}{\operatorname{Cov}}\newcommand{\supp}{\operatorname{supp}}
\newcommand{\R}{\mathbb R}\newcommand{\E}{\mathbb E}\newcommand{\T}{\mathbb T}\newcommand{\Z}{\mathbb Z}
\newcommand{\A}{\mathcal A}\newcommand{\id}{\mathbf 1}
\newcommand{\ket}[1]{\lvert #1\rangle}\newcommand{\bra}[1]{\langle #1\rvert}
\newcommand{\pr}[1]{\ket{#1}\!\bra{#1}}
\newcommand{\dd}{\,\mathrm d}
\newcommand{\Zc}{\mathcal Z}

\newtheorem{theorem}{Theorem}[section]
\newtheorem{proposition}[theorem]{Proposition}

\newtheorem{corollary}[theorem]{Corollary}
\newtheorem{conjecture}[theorem]{Conjecture}
\theoremstyle{remark}

\newcommand{\nug}{\nu_{\mathrm{GPI}}}
\title{What Survives a Weak Limit?\\[4pt]
 {\large\normalfont Spin glasses, large-$N$ holography and turbulent transport}}
\author{Bowen Zhao\\[3pt]\normalfont Beijing Institute of Mathematical Sciences and Applications}
\date{December 2026}
\begin{document}
\pdfbookmark[0]{What Survives a Weak Limit?}{title}
\maketitle
\begin{abstract}
When a measurement fails to converge, different subsequences can retain
different physical predictions. What determines how much weight each
receives? In spin glasses a metastate describes how the equilibrium state
varies with sample size. In turbulent transport the same stirring motion
can produce different limiting dye patterns as molecular diffusivity
vanishes. We ask whether gravity supplies an analogous law on states
reached along subsequences of integer ranks in holography. We conjecture
that its moments give the leading normalized amplitudes for repeated
preparations. In a protected sector of AdS/CFT, measurements on two copies
distinguish fluctuations of an ellipse's orientation within one state from
changes in orientation between limiting states. A charge measurement can
also distinguish two quantum states with the same classical droplet.
We relate the proposal to filtering and Mellin averaging and test replica
normalization in JT gravity. Deriving the law from gravity remains open.

\end{abstract}
\begingroup
\small
\setlength{\parskip}{0pt}
\makeatletter
\renewcommand{\l@section}[2]{\addvspace{0pt}\@dottedtocline{1}{0em}{2.1em}{#1}{#2}}
\makeatother
\setlength{\baselineskip}{12.55pt}
\tableofcontents
\endgroup
\clearpage

\section{Introduction}\label{sec:intro}

Consider the wave $u_h(x)=e^{ix/h}$ on the unit interval. As $h\downarrow0$
the oscillations become invisible to every fixed $L^2$ test function,
\[
 u_h\rightharpoonup0\quad\text{in }L^2(0,1).
\]
Yet a measurement of intensity gives the same answer at every scale,
\[
 |u_h(x)|^2=1,\qquad \|u_h\|_2^2=1.
\]
The phases cancel in $u_h\overline{u_h}$. Taking the weak limit of each
factor separately would lose the entire signal.

What if even the measured quantity fails to converge? A spin near the
center of a magnet may favor opposite directions at different sample
sizes.\footnote{We thank Mingxuan Liu for drawing our attention to this
example.} The concentration of a dye may depend on how its diffusivity
approaches zero. In a gauge theory, an expectation value may keep
oscillating as the rank $N$ increases.

\emph{Failure of convergence need not mean a loss of semiclassical
information.} A wave packet can become arbitrarily narrow while its
center keeps moving. One subsequence can localize at one position and another at a different position. The
preparation tells us which locations are accessible. It leaves a
further question open. What determines their relative probabilities?

The emergence of semiclassical physics from an underlying quantum theory
is fundamentally a problem of convergence. In ordinary quantum mechanics
one studies the expectation values of suitably chosen observables as
$h\to0$, even when the wavefunctions themselves have no strong or
pointwise limit \cite{Zworski}. This perspective is especially useful
in quantum chaos, where erratic microscopic behavior can coexist with
well-defined macroscopic predictions \cite{Dyatlov}. The large-$N$
limit of AdS/CFT raises a closely related question.

\paragraph{Semiclassical defect measures.}
Given normalized states $u_h\in L^2(\R^d)$, one studies
\[
 \omega_h(a)=\langle u_h,a^w(x,hD)u_h\rangle ,
 \qquad a\in C_c^\infty(T^*\R^d).
\]
The test function $a(x,\xi)$ specifies which feature of phase space we probe, and $a^w(x,hD)$ is its Weyl quantization. Under suitable compactness assumptions, including tightness in phase space, there exist a subsequence $h_j\to0$ and a probability measure $\mu$ on phase space such that
\[
 \lim_{j\to\infty}\omega_{h_j}(a)=\int_{T^*\R^d} a\,d\mu
\]
simultaneously for every such $a$ \cite[Sec.~5.1]{Zworski}. 
The measure $\mu$ records the information retained by these measurements. On the unit interval, the two waves \(u_h^\pm(x)=e^{\pm ix/h}\) have identical spatial probability densities and are therefore indistinguishable by position measurements alone. Their semiclassical defect measures, however, distinguish the two directions of propagation,
\[
d\mu_\pm(x,\xi)=\delta(\xi\mp1)\,dx\,d\xi,\qquad 0<x<1.
\]
This dependence on the class of observables will play a central role in our discussion of large-\(N\) holography.

Although every $u_h$ is pure, its limiting classical state need not be a point measure. For exact eigenstates of the one-dimensional oscillator $H=(x^2+\xi^2)/2$ with energies $h(n+\tfrac12)\to E>0$, the defect measure is uniform in time along the classical orbit \cite[Thm.~1]{AMosc},
\[
 \int a\,d\mu_E=\frac1{2\pi}\int_0^{2\pi}
 a(\sqrt{2E}\cos t,\sqrt{2E}\sin t)\,dt,
 \qquad \int x\,d\mu_E=0,\quad \int x^2\,d\mu_E=E .
\]
These are fluctuations within one limit. The sequence of pure states has produced a statistical prediction without an average over $h$.

\paragraph{A wave packet with many limits.}
Consider a normalized coherent state on $\mathbb R$,
\[
 u_h(x)=\frac{1}{(\pi h)^{1/4}}
 \exp\left(-\frac{(x-q_h)^2}{2h}\right)
 \exp\left(\frac{i\xi_0 x}{h}\right),
 \qquad
 q_h=\sin\left(\log\frac1h\right).
\]
As $h\downarrow0$, the wave packet becomes increasingly
localized in phase space, while its spatial center continues
to oscillate between $-1$ and $1$. This simple example
illustrates four features of the semiclassical limit.

\begin{enumerate}

\item \textbf{Semiclassical localization.}
Along any subsequence $h_j\downarrow0$ for which
$q_{h_j}\to q$, the corresponding semiclassical defect
measure is the point mass
\[
 \mu_q=\delta_{(q,\xi_0)}.
\]
Thus each such subsequence describes a particle with
a definite classical position and momentum.

\item \textbf{A continuum of subsequential limits.}
Although the family admits no full-sequence semiclassical
limit, every $q\in[-1,1]$ is reached along some subsequence.
The collection of accessible defect measures is therefore
\[
 \mathcal K_u
 =\left\{\delta_{(q,\xi_0)}:q\in[-1,1]\right\}.
\]

\item \textbf{Restriction to integer ranks.}
In anticipation of the large-$N$ limit in holography,
suppose that the semiclassical parameter is restricted
to $h=1/N$, with $N\in\mathbb N$. Every point in
$[-1,1]$ remains accessible along a subsequence of
integer ranks. The collection $\mathcal K_u$ is unchanged.

\item \textbf{A probability law on subsequential limits.}
The collection of accessible defect measures alone
does not determine their relative probabilities.
One possible prescription is to sample
$t=\log(1/h)$ uniformly over many periods.
This choice is motivated by invariance under
multiplicative rescalings of $h$, which act as
translations of $t$. It induces the arcsine
distribution on the centers,
\[
 d\nu(q)=\frac{dq}{\pi\sqrt{1-q^2}},
 \qquad -1<q<1.
\]
Other sampling prescriptions can give different
probability laws on precisely the same collection
of accessible limits.
\end{enumerate}

Appendix~\ref{app:movingpacket} compares this prescription with one
that makes the centers uniform. Both give mean position zero, but their
mean squares are $1/2$ and $1/3$, respectively. The same set of limits
can therefore lead to different observable predictions.

\subsection{Large rank and the space of subsequential states}\label{intro:large}

How can one follow the same measurement as the rank changes?
A vector at rank $N$ and a vector at rank $N+1$ live in different
Hilbert spaces. We can still specify a family of observables $A_N$,
one at each rank, and compare the numbers they give
\cite{LLtime,LLspace,LiuLect}. Denote the family by $A$ and write
\[
 \omega_N(A)=\langle\Psi_N|A_N|\Psi_N\rangle,\qquad
 \omega(A)=\lim_{N\to\infty}\omega_N(A)
\]
when the limit exists. A state specifies these expectation values
for every observable in the chosen algebra $\A$.

The limiting state determines which measurements can be distinguished.
More precisely, the Gelfand--Naimark--Segal construction represents
the observables as operators on a Hilbert space built from the state.
Their weak operator closure is the von Neumann algebra
\[
 M_\omega=\overline{\pi_\omega(\A)}^{\,\mathrm{WOT}}=\pi_\omega(\A)'' .
\]
In holography this algebra can depend on the semiclassical background
and can retain noncommuting quantum observables \cite{LLspace,LiuLect}.

Kudler-Flam and Witten \cite{KFW} distinguish three possible behaviors of a sequence of pure microscopic states. In the ordering useful here they are
\begin{enumerate}
 \item the sequence converges to a pure state,
 \item the sequence converges to a mixed state,
 \item the sequence has no full-sequence limit.
\end{enumerate}
Purity here refers to the limiting state on the chosen algebra. 

The third possibility is particularly relevant to recent discussions of Euclidean wormholes and baby universes \cite{AS2,AR,AVbaby,Gesteau,KFW,LiuClosed}. Consider a Euclidean preparation of a partially entangled thermal state (PETS). Cutting the preparation open gives a vector on two boundary theories. In the construction of Antonini, Sasieta and Swingle \cite{AS2}, a bulk state on two exteriors $\ell,r$ and a closed component $c$ induces the state
\[
 \rho_{\ell r}=\Tr_c |\Phi_{\ell c r}\rangle\langle\Phi_{\ell c r}|
\]
on the two exteriors \emph{together}. Tracing over $c$ can make this state mixed although the two-sided microscopic state is pure at each rank. The question is how to recover this mixed state when the sequence of boundary expectation values fails to converge. The argument for nonconvergence in \cite{KFW} relies on assumptions about the contributing replica saddles.

In the third case, a useful first step is to collect the states that
the same preparation can approach. Fix a common algebra $\A$ of bounded
observables and let $S(\A)$ denote its space of states. Convergence means
that every fixed expectation value converges.\footnote{We use a unital,
norm-separable $C^*$-algebra. Then $S(\A)$ is compact and metrizable in
the weak-$*$ topology \cite[Ch.~3]{Brezis}. When holographic algebras
depend on the background, identifying the observables to compare is
additional physical input.} Define

\begin{equation}\label{eq:K}
 K_\Psi=\left\{\omega\in S(\A)\ \middle|\
 \begin{array}{l}
 \text{there exists a subsequence }N_j\to\infty\text{ such that}\\
 \omega_{N_j}(A)\to\omega(A)\text{ for every }A\in\A
 \end{array}\right\}.
\end{equation}
The \emph{same} subsequence must work for every observable.
Choosing even ranks for one probe and odd ranks for another could
produce a list of predictions that no state in the sequence approaches.
With our compactness assumptions a nonconvergent sequence has at least
two distinct limits. These can describe different geometries, or
different quantum states on the same geometry. Sections~\ref{sec:llm}
and~\ref{sec:pets} illustrate both possibilities. For a related
extraction under energy bounds see \cite[Sec.~3.2]{Gesteau}.

\paragraph{A common selection problem.}
In a spin glass, fix the couplings and the rule for imposing boundary conditions. The Gibbs state observed in a fixed finite region of the lattice can change repeatedly as the enclosing system grows, even though the couplings within the observation region remain unchanged. Newman and Stein introduced the \emph{metastate} to describe this chaotic size dependence \cite{NSstate,NSmeta,NRS}. A Gibbs state assigns probabilities to spin configurations. A metastate assigns probabilities to Gibbs states.

In a model of turbulent transport, Armstrong and Vicol \cite[Prop.~5.5]{AV} fix the velocity field and the initial dye pattern. Each positive diffusivity gives a unique evolution. Along two sequences of diffusivities tending to zero, the same spatially averaged measurement of dye concentration at a fixed time can have different limits. Ruffenach, Simonnet and Valade \cite{RSV,RSVmeasure} study how sampling diffusivity can select a law on entire evolutions. Their sampling follows the hierarchy of stirring scales in the flow \cite[Sec.~11]{RSVmeasure}.

In either model two measurements can share one sampled volume or diffusivity. In holography, can the gravitational amplitudes themselves tell us which states in $K_\Psi$ the copies share and with what probabilities?

\subsection{Gravitational selection of subsequential limits}\label{intro:gpi}

For independent boundary data in a fixed theory one has
\[
 Z_N[M_1\sqcup M_2]=Z_N[M_1]Z_N[M_2].
\]
A gravitational sum over fillings can also include connected geometries. The double cone gives a semiclassical account of the spectral ramp \cite{Ramp}, and the matrix integral in JT gravity realizes an explicit ensemble \cite{SSS}. For a family with fixed microscopic couplings, Liu's filtering proposal \cite{LiuFilter,LiuOrbit,LiuClosed} and the averaging prescription of Kudler-Flam and Witten \cite{KFW,KFWmellin} raise the question of what information gravity retains about erratic large-$N$ data. We address this question for normalized state amplitudes.

Suppose the same prescription prepares a pure state at every integer
rank. Repeat the \emph{whole} preparation $r$ times, with no extra
constraint linking the copies. In a PETS each copy already includes
both exteriors. Fix the bulk boundary conditions, the rule for sewing
the path integrals and the normalization.

Write $\langle A_1\cdots A_r\rangle_r$ for the leading normalized
gravitational amplitude with $A_i$ inserted on copy $i$. The subscript
counts copies. For example, $\langle A^2\rangle_1$ measures $A^2$ in
one copy, while $\langle A\,A\rangle_2$ measures $A$ once in each of
two copies. Our proposal is that all copies share a single limiting
state, with gravity determining its probability.

\begin{conjecture}[Gravitational selection of subsequential limits, open]\label{conj:gpi}
For a preparation with a semiclassical gravitational description as above, the gravitational path integral selects a distinguished Borel probability measure $\nug$ supported on $K_\Psi$. Its one-copy state is the barycenter
\begin{equation}\label{eq:bary}
 \omega_{\mathrm{GPI}}(A)=\langle A\rangle_1=\int_{K_\Psi}\omega(A)\dd\nug(\omega).
\end{equation}
The same measure gives every leading normalized replica amplitude,
\begin{equation}\label{eq:target}
 \boxed{\displaystyle \langle A_1\cdots A_r\rangle_r=\int_{K_\Psi}
       \prod_{i=1}^r\omega(A_i)\dd\nug(\omega),\qquad r\ge1 .}
\end{equation}
\end{conjecture}

We call this law a \emph{gravitational metastate}. For self-adjoint
observables the conjecture gives
\begin{equation}\label{eq:GPIcovariance}
 \langle A\,B\rangle_2-\langle A\rangle_1\langle B\rangle_1
 =\Cov_{\nug}\big(\omega(A),\omega(B)\big).
\end{equation}
An observable can fluctuate in each state even when its mean is zero
in every state. In that case $\langle A^2\rangle_1$ can be positive,
but $\langle A\,A\rangle_2=0$. The connected two-copy amplitude
measures how the means vary \emph{between} limiting states.

If the full sequence converges, the conjecture predicts factorization
at leading order, even for a mixed limit. Subleading wormhole
contributions can still occur. The central question is whether gravity
itself supplies weights on the accessible states, without prescribing
an average over rank or introducing an ensemble of boundary theories.
Compactness alone supplies no weights.

Bahiru \cite[Secs.~3--5, in particular Eqs.~(4.15)--(4.19)]{Bahiru} has proposed a closely related prescription in which all boundaries share an ultralimit. On the fixed separable algebra used here, the possible free-ultrafilter limits coincide with the ordinary subsequential limits. Appendix~\ref{app:lift} states the precise equivalence for products of bounded expectation values. The additional physical question in either formulation is the selection of the law.

\paragraph{Plan of the survey.}
Section~\ref{sec:spin} introduces the metastate through a magnet whose
central spin can remember the distant boundary. Section~\ref{sec:law}
explains how repeated measurements test the conjecture and what the
quantum de Finetti theorem guarantees. Sections~\ref{sec:llm}
and~\ref{sec:pets} give two tests in a protected sector of AdS/CFT.
Sections~\ref{sec:trace}--\ref{sec:melmain} ask how a filter or a
sampling rule selects probabilities, drawing on turbulent transport
and Mellin averaging. Sections~\ref{sec:gselection} and~\ref{sec:outlook}
return to gravity. Can adding an unobserved copy change the prediction
for the first?

\section{Spin glasses and chaotic size dependence}\label{sec:spin}

Consider two neighboring spins near the center of a sample. At a fixed
temperature, repeated measurements tell us how often the two spins point
in the same direction. Suppose we know this probability exactly for each
finite sample. Does it approach a definite value as the sample grows?

Newman and Stein asked how to describe the thermodynamic limit when
local correlations continue to vary with system size
\cite{NSstate,NSmeta}. We review their construction of the
\emph{metastate}, following also Newman, Read and Stein \cite{NRS}.
The key distinction is between thermal fluctuations at a given size
and changes in the thermal averages themselves as the size varies.

\subsection{A fixed observation window in a growing system}

In the Edwards--Anderson model \cite{EA}, each site $i\in\Z^d$ carries
an Ising spin $\sigma_i=\pm1$. The coupling $J_{ij}$ between neighboring
spins favors alignment if it is positive and opposite orientations if it
is negative. These preferences can conflict. On a square with three
positive bonds and one negative bond, following the preferred
orientations around the square would reverse the initial spin.
At least one bond must remain unsatisfied. This is \emph{frustration}.

Draw the couplings $J=(J_{ij})$ once on the infinite lattice, for example
as independent standard Gaussian variables. Fix an increasing sequence
of side lengths $L_1,L_2,\ldots$ independently of $J$. At each size
$L=L_j$, construct the Gibbs state in a cube $\Lambda_L$ centered at
the origin, using the same inverse temperature $\beta$ and the same
boundary rule, for example free boundaries. The energy and the probability
of a spin configuration $\sigma$ are
\[
 H_{J,L}(\sigma)=-\sum_{\langle i,j\rangle}J_{ij}\sigma_i\sigma_j,
 \qquad
 \rho_{J,L}(\sigma)=\frac{e^{-\beta H_{J,L}(\sigma)}}{Z_{J,L}}.
\]

\paragraph{What stays fixed as the sample grows?}
When we enlarge the cube, we keep all the couplings in its interior
fixed. The spins there are free to change. At each size we compute
the Gibbs distribution anew on the entire cube. To compare the results, observe
the same small cube $\Lambda_W$ around the origin, keeping $W$ fixed
as $L\to\infty$. This is the \emph{observation window}.

The probability of seeing a pattern $\tau$ in the window is obtained
by summing over the spins outside it,
\[
 \rho_{J,L}^{W}(\tau)
 =\sum_{\sigma:\,\sigma|_{\Lambda_W}=\tau}\rho_{J,L}(\sigma).
\]
This sum explains how enlarging the system can affect a local
measurement. Adding spins far from the window can change the relative
statistical weights of the patterns $\tau$ even when the interactions
inside the window stay the same. For the two spins in our
opening question, at sites $0$ and $e_1=(1,0,\ldots,0)$, the probability
of alignment is
\[
 \Pr\nolimits_{J,L}(\sigma_0=\sigma_{e_1})
 =\tfrac12\big[1+\rho_{J,L}(\sigma_0\sigma_{e_1})\big].
\]
The thermal average has already been taken at each size. Any remaining
variation with $L$ reflects a change in the local equilibrium statistics.

We say that the Gibbs states converge \emph{locally} if the probability
of every pattern in every fixed window converges. Failure of local
convergence along the prescribed sequence of sizes is called
\emph{chaotic size dependence} \cite{NSstate,NSmeta}.%
\footnote{For a rigorous example with disordered bonds, consider the
mean-field Sherrington--Kirkpatrick model. At sufficiently low positive
temperature, for each sequence of sizes prescribed independently of the
couplings, the correlation of a fixed pair of spins almost surely fails
to converge \cite[Thm.~1]{NSsk}.}

\subsection{What a metastate records}\label{spin:windows}

A finite window admits only finitely many spin patterns. We can therefore
choose a subsequence of sizes along which all their probabilities
converge. Repeating this for successively larger windows and taking a
diagonal subsequence gives convergence in every fixed window along the
\emph{same} subsequence. For finite-range interactions the resulting
local distributions define an infinite-volume Gibbs state $\Gamma$
\cite{NRS}.

Different subsequences may yield different limiting states. As in
\eqref{eq:K}, collect all the limits accessible from the prescribed
sequence,
\begin{equation}\label{spin:cluster}
 K_J=\big\{\Gamma:\rho_{J,L_{j_k}}\rightharpoonup\Gamma
             \text{ locally along some }j_k\to\infty\big\}.
\end{equation}
The set $K_J$ tells us which states we can reach. Fix a window and
a tolerance. For what fraction of the sizes do the probabilities of
all patterns in that window agree, within this tolerance, with those
predicted by a given $\Gamma\in K_J$?

\paragraph{Sampling system sizes.}
Choose one of the first $M$ sizes with equal probability and record
the entire Gibbs distribution at that size. This procedure gives the
empirical measure of Newman and Stein \cite[Sec.~V]{NSmeta},
\begin{equation}\label{spin:hist}
 \kappa_{J,M}=\frac1M\sum_{j=1}^M\delta_{\rho_{J,L_j}}.
\end{equation}
Here $L_j$ is the side length of a cube and $M$ counts the sizes in
the average. If $U$ denotes the set of states that agree with $\Gamma$
to the chosen tolerance in the window, then $\kappa_{J,M}(U)$ is
precisely the fraction of the first $M$ sizes that pass this test.%
\footnote{To put all the distributions on a common configuration space,
extend each by independent fair spins outside its cube. This convention
has no effect on a fixed window once the cube contains it.}

Suppose for simplicity that $\kappa_{J,M}\rightharpoonup\kappa_J$ as
$M\to\infty$. We call this limiting probability measure the \emph{empirical metastate}. A Gibbs state assigns probabilities to spin configurations.
The \emph{metastate} $\kappa_J$ assigns probabilities to
Gibbs states.%
\footnote{Aizenman and Wehr take a joint limit of the disorder and the
finite-volume Gibbs state, then condition on the disorder. For periodic
boundaries the two constructions agree for almost every $J$ along a
suitable common sequence of sizes chosen independently of $J$
\cite{AW,NScommon,NRS}.}
Its support satisfies
\begin{equation}\label{spin:support}
 \supp\kappa_J\subseteq K_J.
\end{equation}
A state approached only at sizes with indices $1,4,9,16,\ldots$,
for example, can receive zero weight. 
Appendix~\ref{app:metastate} gives the proof and treats the case in which the empirical measures converge only along a subsequence of cutoffs $M_k$.

\paragraph{What does the average retain?}
For a local observable $A$, each size contributes one thermal mean
$\rho_{J,L_j}(A)$. Averaging these numbers gives the prediction of
the \emph{metastate-averaged state} $\bar\Gamma_J$
\cite[Eqs.~(22)--(23)]{NSmeta},

\begin{equation}\label{spin:barycenter}
 \lim_{M\to\infty}\frac1M\sum_{j=1}^M\rho_{J,L_j}(A)
 =\int_{K_J}\Gamma(A)\dd\kappa_J(\Gamma)
 =\bar\Gamma_J(A).
\end{equation}
The state $\bar\Gamma_J$ is the barycenter of $\kappa_J$.%
\footnote{The average over sizes in \eqref{spin:barycenter} is
analogous to the average over rank in \cite[Eq.~(2.2)]{KFW}.}
If $\bar\Gamma_J(A)=0$, did the thermal means tend to zero, or
did positive and negative means cancel?

\paragraph{Two replicas.}
Choose a size uniformly from the first $M$ sizes. Draw two independent
thermal configurations at that size, keeping $J$ fixed. At a given size $L_j$ the mean
product of the two measurements of $A$ is $\rho_{J,L_j}(A)^2$.
Thus choosing one size for both copies gives the mean of the squares.
Choosing a size separately for each gives the square of the mean.
In the limit the two joint distributions are
\begin{equation}\label{spin:rni}
 \underbrace{\int_{K_J}\Gamma^{\otimes2}\dd\kappa_J(\Gamma)}_{\text{one common size}}
 \qquad\text{and}\qquad
 \underbrace{\bar\Gamma_J^{\otimes2}}_{\text{sizes chosen independently}} .
\end{equation}
The difference in their predictions for the product is
\begin{equation}\label{spin:covariance}
 \int_{K_J}\Gamma(A)^2\dd\kappa_J(\Gamma)-\bar\Gamma_J(A)^2
 =\Var_{\kappa_J}\big(\Gamma(A)\big).
\end{equation}

Thus two replicas that are independent at every fixed size can become
correlated when we average over their common size. Newman and Stein
call this phenomenon \emph{replica non-independence}
\cite[Sec.~VI, Eqs.~(28)--(30)]{NSmeta}.

\subsection{Two ways to obtain zero magnetization}\label{spin:ising}

To see the distinction explicitly, consider the nearest-neighbor
Ising ferromagnet on the square lattice at zero magnetic field and
sufficiently low positive temperature. All nearest-neighbor couplings now equal one. The two magnetized phases $\Gamma_+$ and
$\Gamma_-$ have opposite mean spins at the origin,
\[
 \Gamma_\pm(\sigma_0)=\pm m_\beta,\qquad m_\beta>0.
\]
We compare two boundary prescriptions that give the same one-copy
state $\bar\Gamma=\tfrac12(\Gamma_++\Gamma_-)$ for different reasons.

\paragraph{Periodic boundaries.}
At every size, each configuration and its global spin reversal have
equal probability. In particular, the mean spin at the origin vanishes.
By the Aizenman--Higuchi theorem, every infinite-volume Gibbs state
in this model is a mixture of the two phases \cite{CV}. Spin reversal
forces their weights to be equal in any limit. The full sequence
therefore converges to the single mixed state $\bar\Gamma$, and
$\kappa_{\rm per}=\delta_{\bar\Gamma}$.%
\footnote{A similar point applies near the Hawking--Page transition
\cite{HP,WittenHP}. If both phases and their weights converge, the
equilibrium state has a single limit even when tunnelling is strongly
suppressed \cite[Fig.~2 and Sec.~5]{AGLW}.}

\paragraph{Frozen random boundaries.}
Assign independent fair signs $\eta_i$ to the lattice sites once.
For each successive square $[-n,n]^2\cap\Z^2$, fix its neighboring exterior spins to their assigned
signs. As the square grows, a different set of sites forms its boundary.
For almost every assignment, van Enter, Neto\v{c}n\'y and Schaap
\cite[Thm.~3.4]{vENS} show that the empirical metastate over
successive squares is
\[
 \kappa_\eta=\tfrac12\delta_{\Gamma_+}+\tfrac12\delta_{\Gamma_-}.
\]
Thus the local statistics are close to those of the positive phase
for half the sizes in the limit, and to those of the negative phase
for the other half.

\paragraph{Measuring the central spin.}
Both metastates have barycenter $\bar\Gamma$, so their one-copy
predictions agree for every local observable. In particular,
$\bar\Gamma(\sigma_0)=0$ and $\bar\Gamma(\sigma_0^2)=1$.
Now measure the central spin once in each of two replicas at a common
size and average their product over sizes. The result is
\[
 \int\Gamma(\sigma_0)^2\dd\kappa(\Gamma)=
 \begin{cases}
  0,&\kappa=\kappa_{\rm per},\\
  m_\beta^2,&\kappa=\kappa_\eta.
 \end{cases}
\]
With periodic boundaries the thermal mean vanishes before we square it.
The two phases enter the decomposition of a single limiting state.
With frozen random boundaries the two phases occur as distinct
subsequential limits. The replicas typically share a mean close to
$+m_\beta$ or $-m_\beta$, and either sign gives the same square.

This is the distinction that the gravitational covariance
\eqref{eq:GPIcovariance} is meant to detect. In the Ising example,
the weights come from counting system sizes. In gravity, deriving
the weights is part of the problem. Section~\ref{sec:llm} gives an
example in which the orientation of an ellipse plays the role of
the sign of the magnetization.

\section{Gravitational metastates and the quantum de Finetti theorem}\label{sec:law}

The magnet in Section~\ref{spin:ising} has zero mean spin under both
boundary prescriptions. Yet two copies reveal whether the thermal mean
itself changes sign with the size. The same question arises if gravity
predicts a mixed state. Does the entire microscopic sequence converge
to that state, or is gravity combining different limits?

\subsection{Probability within a state and probability over states}

Imagine measuring $A$ many times with the limiting state $\eta$ held
fixed. The results fluctuate around $\eta(A)$. Repeat the experiment
in a different accessible state and the mean itself can change.
For a self-adjoint $A$, if one probability law on $K_\Psi$ gives
all replica moments, the usual rule for the variance reads
\begin{equation}\label{eq:variance}
 \underbrace{\langle A^2\rangle_1-\langle A\rangle_1^2}_{\text{total variance}}
 =\underbrace{\langle A^2\rangle_1-\langle A\,A\rangle_2}_{\text{mean variance within a state}}
 +\underbrace{\langle A\,A\rangle_2-\langle A\rangle_1^2}_{\text{variance of the state means}} .
\end{equation}
The second term is the connected two-copy amplitude. The first can
be large even when only one limiting state is accessible. For the
oscillator eigenstates of Section~\ref{sec:intro}, for instance,
the particle's position varies along the classical orbit, while its
mean position is zero along every subsequence.

\subsection{Two sequences of pure spins}\label{sec:twospinmeasure}
Prepare a chain of $N$ spins and observe a fixed number $m$ near
one end. As the chain grows the observer keeps access to the same sites.
Allowing every finite $m$ gives the local observables, whose norm closure
is our common algebra. Any fixed choice of state on sites beyond $N$
gives the same limiting predictions.\footnote{The illustration is adapted from a talk by Jonah Kudler-Flam. See also Kudler-Flam and Witten \cite[Sec.~2, Eqs.~(2.1)--(2.2)]{KFW}.}
Write $\ket{U_N}=\ket{\uparrow}^{\otimes N}$ and $\ket{D_N}=\ket{\downarrow}^{\otimes N}$ with local limits $\eta_+,\eta_-$. Compare
\[
 \ket{C_N}=\frac{\ket{U_N}+\ket{D_N}}{\sqrt2},
 \qquad
 \ket{F_N}=\begin{cases}\ket{U_N},&N\ \text{even},\\
                         \ket{D_N},&N\ \text{odd}.\end{cases}
\]
For $N>m$ the interference term of $C_N$ contains $\langle\uparrow|\downarrow\rangle^{N-m}=0$. Thus $C_N$ has a full local limit $\eta_0=(\eta_++\eta_-)/2$. The even and odd subsequences of $F_N$ give its only two limits. Thus
\[
 K_C=\{\eta_0\},\qquad K_F=\{\eta_+,\eta_-\}.
\]
For the first spin $A=\sigma_z^{(1)}$, the mean in $C_N$ vanishes while that in $F_N$ equals $(-1)^N$.
Giving the two limits of $F_N$ equal weights reproduces $\eta_0$ on
every local observable. The following test works for any weights.
Since $A^2=\id$, both preparations give $\langle A^2\rangle_1=1$.
At each size the mean product on two independent chains is
$\omega_N(A)^2$. Its limit fixes the two-copy prediction
\[
 \langle A\,A\rangle_2=
 \begin{cases}
  0,&\text{for }C_N,\\
  1,&\text{for }F_N.
 \end{cases}
\]
For $F_N$, the product of expectation values converges even though each factor oscillates.

\subsection{What quantum de Finetti guarantees and what the conjecture adds}

The conjecture makes two claims. One probability law describes every
number of copies, and the states it samples occur as limits of the
specified microscopic sequence. Which of these claims follows from
general principles?

Suppose that the amplitudes give a normalized positive quantum state
for every number of copies.\footnote{More precisely, the brackets
extend linearly to a state on $\A^{\otimes_{\min}r}$, with
$\langle\id^{\otimes r}\rangle_r=1$ and
$\langle B^*B\rangle_r\geq0$ for every operator $B$ in that algebra.}
Assume that relabelling the copies leaves the predictions unchanged.
This is \emph{exchangeability}, a natural symmetry for identical
boundary preparations \cite[Eq.~(2.16)]{MM}. Finally, assume that
adding a copy on which nothing is measured leaves the result unchanged,

\begin{equation}\label{eq:deletion4}
 \langle A_1\cdots A_r\,\id\rangle_{r+1}=\langle A_1\cdots A_r\rangle_r,
 \qquad\text{in particular}\quad \langle A\,\id\rangle_2=\langle A\rangle_1.
\end{equation}
This last assumption requires a check in gravity
\cite{MMObs,RW,MaxBit}. Inserting the identity in a thermal trace
still leaves a boundary circle in the gravitational path integral.
Section~\ref{sec:gselection} asks when that circle cancels out.

Under these assumptions, St{\o}rmer's quantum de Finetti theorem
\cite{Stormer} gives a unique probability law $\kappa$ on the
space of all states,

\begin{equation}\label{eq:definetti}
 \boxed{\displaystyle \langle A_1\cdots A_r\rangle_r=
 \int_{S(\A)}\prod_{i=1}^r\eta(A_i)\dd\kappa(\eta),\qquad r\ge1 .}
\end{equation}
The full hierarchy determines $\kappa$, whose support may include mixed states. Conjecture~\ref{conj:gpi} adds a microscopic constraint. The law inferred from gravity must give probability one to the subsequential limits of the prescribed preparation,
\begin{equation}\label{eq:support4}
 \boxed{\kappa(K_\Psi)=1,\qquad \nug=\kappa\big|_{K_\Psi}.}
\end{equation}

\paragraph{How the microscopic preparation rules out a candidate.}
Fix the alternating sequence $F_N$. Suppose the one-copy state
predicted by gravity is $\eta_0=(\eta_++\eta_-)/2$.
Here are two ways to extend that prediction to $r$ copies,
\[
 \begin{array}{ll}
 \text{Prepare each copy independently in }\eta_0&
       \eta_0^{\otimes r},\\[2pt]
 \text{Choose one polarization for all copies}&
       \tfrac12(\eta_+^{\otimes r}+\eta_-^{\otimes r}).
 \end{array}
\]
Both satisfy the assumptions of the theorem. The first law puts
all its weight on $\eta_0$, a state never reached by $F_N$.
The second puts half the weight on each of the two accessible limits
and passes the support test. A decomposition of the one-copy state
can tell us how to reproduce its mean. Only the microscopic sequence
can tell us which components actually occur as limits.

\subsection{Microscopic constraints on gravitational replica amplitudes}
\label{sec:tests44}

Can we test the support condition \eqref{eq:support4}
without first determining the gravitational probability weights?

Recall the alternating preparation $F_N$. For
$A=\sigma_z^{(1)}$, the expectation value oscillates
with $N$, yet its square is identically one.
Every accessible state therefore satisfies $\eta(A)^2=1$,
and the conjecture predicts $\langle A\,A\rangle_2=1$ independently
of the weights.

Now consider the transverse spin $B=\sigma_x^{(1)}$.
Since both limiting states are polarized along the $z$-axis,
$\eta_\pm(B)=0$, whereas $B^2=\id$. Consequently,
\[
 \langle B^2\rangle_1=1,\qquad \langle B\,B\rangle_2=0.
\]
All fluctuations of the transverse spin occur within
each limiting state.

More generally, if a product at common rank converges, its limit
is the same along every subsequence. The conjecture then fixes the
corresponding replica amplitude,
\[
 \boxed{
 \lim_{N\to\infty}\prod_{i=1}^r\omega_N(A_i)=c
 \quad\Longrightarrow\quad
 \langle A_1\cdots A_r\rangle_r=c .
 }
\]
The individual factors need not converge.

\paragraph{A general criterion.}
Consider a formal real polynomial $P(\omega_N)$ in the expectation
values of finitely many self-adjoint observables.
Define its gravitational counterpart $P_{\mathrm{GPI}}$
by applying the following rule term by term
\[
 \omega_N(A_1)\cdots\omega_N(A_r)
 \longmapsto \langle A_1\cdots A_r\rangle_r,
\]
leaving constants unchanged. The conjecture implies
\[
 P_{\mathrm{GPI}}
 =\int_{K_\Psi}P(\eta)\dd\nug(\eta).
\]
This average must lie between the smallest and largest
subsequential limits of $P(\omega_N)$. Imposing this
requirement on all polynomials is also sufficient.

\begin{theorem}[A criterion for gravitational metastates]
\label{thm:support}
Suppose that at every copy number the replica amplitudes are real,
symmetric and multilinear on self-adjoint observables.
A probability measure on $K_\Psi$ represents these
amplitudes as in \eqref{eq:target} if and only if
\[
 \boxed{
 \liminf_{N\to\infty}P(\omega_N)
 \leq P_{\mathrm{GPI}}\leq
 \limsup_{N\to\infty}P(\omega_N)
 }
\]
for every such polynomial $P$.
The representing measure is then unique.
\end{theorem}

\begin{proof}
By compactness and continuity, the lower and upper
limits are respectively the minimum and maximum of
$P$ on $K_\Psi$. Necessity follows by integration.

Conversely, the inequalities imply that
$P_{\mathrm{GPI}}=0$ whenever $P$ vanishes on $K_\Psi$.
Thus $P\mapsto P_{\mathrm{GPI}}$ defines a positive
normalized linear functional on the polynomial
functions on $K_\Psi$, satisfying
$|P_{\mathrm{GPI}}|\leq\|P\|_{C(K_\Psi)}$.
These functions contain constants and separate states.
The Stone--Weierstrass theorem gives uniform density
in $C(K_\Psi,\mathbb R)$, and the Riesz representation
theorem gives the unique probability measure.
\end{proof}

Applied to linear expressions, the test says that the one-copy
prediction must be an average of accessible states. Equivalently,
it belongs to the weak-$*$ closed convex hull of $K_\Psi$.
Two copies already detect whether the probability
measure is concentrated on a single state. Indeed,
\[
 \langle A\,A\rangle_2-\langle A\rangle_1^2
 =\Var_{\nug}\big(\eta(A)\big)
\]
vanishes for every self-adjoint $A$ precisely when
$\nug$ is a point mass, since observables separate states.

The next two sections illustrate how microscopic
calculations can constrain gravitational replica
amplitudes even when the probability weights remain
unknown.

\section{Two levels of probability in the LLM model}\label{sec:llm}

In the half-BPS sector of $\mathrm{AdS}_5/\mathrm{CFT}_4$, Lin, Lunin
and Maldacena (LLM) describe geometries in terms of droplets in the
one-particle phase space of free fermions \cite{llmCJR,llmBerenstein,llmLLM}.
Suppose the major axis of an elliptical droplet is uniformly distributed.
Does its orientation fluctuate within one limiting state, or does it
label distinct states reached along different subsequences?

The LLM model realizes both possibilities. A fixed-charge preparation
$\Psi_N$ converges to a mixed state on the algebra of shapes. A second
preparation $\Xi_N$ has a continuum of limits, each with a definite
orientation. A uniform mixture of these limits reproduces every one-copy
shape measurement of $\Psi_N$. A two-copy measurement distinguishes
the preparations for \emph{any} choice of weights on the limits of $\Xi_N$.

\subsection{From a matrix to a droplet}\label{llm:review}

The key simplification is that a many-body quantum state has a
geometric description. In the ground state the fermions fill a disk.
A collective excitation can stretch the disk into an ellipse or open
a hole at its center. We first identify the variables in which these
pictures have a precise meaning.

In $U(N)$ $\mathcal N=4$ super Yang--Mills theory on the unit three-sphere,
choose the complex adjoint scalar $Z=(X^1+iX^2)/\sqrt2$ of charge one
under a $U(1)$ R-symmetry. Gauge-invariant holomorphic polynomials in $Z$
create half-BPS states of excitation energy equal to their charge $J$.
We include the free trace oscillator. The Schur polynomials $\chi_R(Z)$
give an orthogonal basis labelled by Young diagrams with at most $N$ rows.
The Vandermonde determinant makes the eigenvalue wavefunction antisymmetric,
giving $N$ fermions in a one-dimensional harmonic oscillator
\cite{llmCJR,llmBerenstein}. The row lengths $R_i$ specify the occupied levels,
\[
 n_i=R_i+N-i,\qquad J=\sum_{i=1}^N\hat n_i-\frac{N(N-1)}2,
 \qquad J\ket R=|R|\ket R,\quad |R|=\sum_i R_i .
\]
Here $n_i$ are the occupied eigenvalues of the one-particle number
operator $\hat n$, and $\hat n_i$ acts on the $i$th particle coordinate.

The empty diagram gives the ground state $\Omega_N$, with levels
$0,\ldots,N-1$ occupied. Semiclassically this \emph{Fermi sea} is a disk.
Since the oscillator Hamiltonian is $H=(X^2+P^2)/2$ and the highest
occupied energy is $N-1/2$, its boundary, the \emph{Fermi surface},
lies at $X^2+P^2\simeq2N$. Rescaling both coordinates by $\sqrt N$
keeps the disk of finite size. With $[\hat X,\hat P]=i$ we have
\[
 \hat x=\frac{\hat X}{\sqrt N},\quad \hat p=\frac{\hat P}{\sqrt N},\quad [\hat x,\hat p]=\frac{i}{N},
 \qquad z=(x,p),\quad w=\frac{x+ip}{\sqrt2},\quad d\nu=\frac{dx\,dp}{2\pi}=\frac{d^2w}{\pi}.
\]
Each occupied cell has $d\nu$-area $1/N$. A \emph{classical filling} $0\le u\le1$ records the local fraction occupied. For a one-particle observable, or \emph{symbol}, $a$, write
\begin{equation}\label{llm:filling}
 u(a)=\int a(z)u(z)\,d\nu(z),\qquad u(1)=1\quad\text{if no mass escapes to infinity.}
\end{equation}

\paragraph{Which geometry does a filling specify?}
In the type IIB solutions of LLM, the phase plane $z=(x,p)$ is the
boundary $y=0$ of an auxiliary half-space. The geometry is determined
by a scalar field $z_{\rm LLM}(z,y)$ with boundary value $1/2-u(z)$.
The $SO(4)\times SO(4)$ symmetry acts on two three-spheres associated respectively
with $\mathrm{AdS}_5$ and $S^5$ in the vacuum. For regularity at $y=0$,
the first sphere shrinks in black regions ($u=1$) and the second in
white regions ($u=0$). For a general filling, the field is
\cite[Sec.~2, Eq.~(2.14)]{llmLLM}
\begin{equation}\label{llm:kernel}
 \frac12-z_{\rm LLM}(z,y)
 =\frac{y^2}{\pi}\int_{\R^2}
 \frac{u(z')\,d^2z'}{(|z-z'|^2+y^2)^2},
 \qquad y>0 .
\end{equation}
For a black-and-white droplet, $u=\id_D$ is the characteristic function
of the occupied region $D$. The unit disk $|w|\le1$ gives the
$\mathrm{AdS}_5\times S^5$ vacuum. Consider a centered ellipse $D_\theta$ of the same area in the
$w$-plane. Its major axis makes an angle $\theta$ with the real axis. Averaging over orientations produces a gray region where
$0<u<1$. The field in \eqref{llm:kernel} averages linearly, while the
metric depends nonlinearly on it. The gray profile fails the regularity
condition even though each ellipse gives a smooth geometry
\cite{llmEntropy,llmAnatomy}.

The radial moment $m_{\rm rad}=u(|w|^2)$ and the complex quadrupole
$M_2(u)=u(w^2)$ describe the trace and traceless parts of the
second moment matrix,
\begin{equation}\label{llm:tensor}
 \int zz^{\mathsf T}u\,d\nu=
 \begin{pmatrix}
 m_{\rm rad}+\Re M_2&\Im M_2\\
 \Im M_2&m_{\rm rad}-\Re M_2
 \end{pmatrix}.
\end{equation}
A rotation through $\theta$ leaves the half-trace $m_{\rm rad}$
unchanged and multiplies $M_2$ by $e^{2i\theta}$. For an ellipse
with semiaxes $e^r,e^{-r}$, $r>0$, we have
\[
 M_2(u_\theta)=\tfrac14(e^{2r}-e^{-2r})e^{2i\theta},
 \qquad u_\theta=\id_{D_\theta}.
\]
Thus the magnitude measures the elongation, and half the phase
gives the orientation of the major axis modulo $\pi$.

\subsection{From collective measurements to a law on fillings}\label{llm:observables}

How could one tell a randomly oriented ellipse from the gray profile
obtained by averaging all its orientations? Both have zero mean
quadrupole. Its squared magnitude is positive for every ellipse and
zero for the gray profile. To see which answer the quantum state gives,
we need the means of products of collective observables.

For a continuous symbol $a\in C_0(\R^2)$ vanishing at infinity, define
its one-particle operator $T_N(a)$ using oscillator coherent states,
\begin{equation}\label{llm:antiwick}
 \ket{z;N}=e^{-N|w|^2/2}\sum_{n\ge0}\frac{(\sqrt N\,w)^n}{\sqrt{n!}}\ket n,\qquad
 T_N(a)=N\int a(z)\pr{z;N}\,d\nu(z).
\end{equation}
The coherent states resolve the identity, $T_N(1)=\id$, and
$0\le a\le1$ implies $0\le T_N(a)\le\id$. This is anti-Wick quantization
at $h=1/N$, equivalent to Weyl quantization after Gaussian smoothing
on the scale $\sqrt h$ \cite[Sec.~2.1]{llmKeller}.

The collective observable $Q_N(a)$ measures the average of $a$ over
all $N$ fermions. It is the quantum counterpart of the classical
average $u(a)$ in \eqref{llm:filling},
\begin{equation}\label{llm:average}
 Q_N(a)=\left.\frac1N\sum_{i=1}^N
 \id^{\otimes(i-1)}\otimes T_N(a)\otimes\id^{\otimes(N-i)}\right|_{\wedge^N L^2(\R)}.
\end{equation}
In particular, $Q_N(w^2)$ is the quantum quadrupole corresponding to
$M_2(u)=u(w^2)$. Since $w^2=(x^2-p^2)/2+ixp$, its real part compares
the spread along the $x$- and $p$-axes, and its imaginary part compares
the spread along the two diagonals.
The radial observable measures the charge. Since
$T_N(|w|^2)=(\hat n+1)/N$, we obtain
\begin{equation}\label{llm:energy}
 Q_N(|w|^2)
 =\frac1{N^2}\sum_{i=1}^N(\hat n_i+1)
 =\frac12+\frac{J}{N^2}+\frac1{2N}.
\end{equation}
The vacuum value approaches $1/2$, the radial moment of the unit disk.

To compare different ranks within the framework of
Section~1, fix the unital $C^*$-algebra generated by
the sequences $(Q_N(a))_N$ for $a\in C_0(\R^2)$,
equipped with the supremum norm. This algebra is
separable since $C_0(\R^2)$ is separable and
$\|Q_N(a)\|\leq\|a\|_\infty$. An observable $A\in\mathcal A$ is thus a sequence
$A=(A_N)_{N\geq1}$ of operators acting on the respective Hilbert spaces $\mathcal H_N$.
Each microscopic state $\ket{\Psi_N}$ defines a state on this common algebra by
\[
 \omega_N(A)=\langle\Psi_N|A_N|\Psi_N\rangle.
\]

Since operators acting on different particle coordinates
commute, we have
\[
 \|[Q_N(a),Q_N(b)]\|
 \leq\frac{2}{N}\|a\|_\infty\|b\|_\infty.
\]
Thus the macroscopic shape observables become commutative
in the large-$N$ limit, admitting a classical probabilistic
description.

Fournais, Lewin and Solovej (FLS) study $N$ fermions in $d$ spatial
dimensions at $h=N^{-1/d}$. Their Theorem~2.1 gives limits of the
phase-space densities of every fixed number of particles along a
common subsequence \cite{llmFLS}. For our observables in $d=1$ it gives
the following result.

\begin{proposition}[FLS for collective measurements]\label{llm:fls}
Every sequence of normalized fermionic vectors admits a subsequence $N_\ell$ and a probability $\mathcal P$ on the fillings $0\le u\le1$, $u(1)\le1$, such that for every fixed $s\ge1$ and $a_j\in C_0(\R^2)$,
\begin{equation}\label{llm:words}
 \lim_{\ell\to\infty}\left\langle\prod_{j=1}^s Q_{N_\ell}(a_j)\right\rangle
 =\int\prod_{j=1}^s u(a_j)\,d\mathcal P(u).
\end{equation}
These moments determine $\mathcal P$ in the vague topology of $u\,d\nu$. A uniform bound on $\langle Q_N(|w|^2)\rangle$ implies $u(1)=1$ almost surely.
\end{proposition}

Every factor on the right sees the \emph{same} filling. Along this
subsequence, $\langle Q_N(a)^2\rangle$ averages $u(a)^2$ in the limit,
whereas $\langle Q_N(a^2)\rangle$ averages $u(a^2)$.
The law $\mathcal P$ describes fluctuations within one limiting
state. A probability on the limiting states themselves is the second
level. Appendix~\ref{app:fls} gives the proof and an example with
an annular droplet.

The quadratic symbols $|w|^2$ and $w^2$ are useful for identifying
the droplet, but they are unbounded. For the two preparations below,
Appendices~\ref{app:ellipse} and~\ref{app:phase} control the contribution
from distant fermions and justify removing a cutoff in the first two
moments. The replica test itself uses bounded observables.

\subsection{A single limiting state at fixed charge}\label{llm:fixed}

Start with a state of definite charge. A rotation can then change
only the overall phase of the vector. Can such a state still describe
an elongated droplet? Consider
\begin{equation}\label{llm:phi}
 \Psi_N=\frac{(\Tr Z^2)^{k_N}\Omega_N}{\|(\Tr Z^2)^{k_N}\Omega_N\|},
 \qquad J\Psi_N=2k_N\Psi_N,\qquad
 \frac{2k_N}{N^2}\longrightarrow\lambda>0 .
\end{equation}
Each factor of $\Tr Z^2$ adds two units of charge. Since $J$ generates
phase-space rotations, $e^{i\theta J}\Psi_N=e^{2ik_N\theta}\Psi_N$.
The physical state is therefore rotation invariant at every rank.

The limiting charge $\lambda$ in units of $N^2$ determines the
deformation $r$ and the quadrupole magnitude $q$ of the ellipse,
\[
 \sinh^2 r=\lambda,\qquad q=\sinh r\cosh r=\sqrt{\lambda(1+\lambda)}.
\]
Anempodistov et al.\ \cite[Sec.~3.4]{llmAHKM} found the elliptical
saddle for this trace power. Orbit averaging at fixed charge also
arises for giant gravitons \cite[Sec.~2]{OrbitHW}. Aprile, Dorigoni and
Treilis \cite[Sec.~5, Eqs.~(5.15)--(5.20)]{llmADT} compare fixed-charge
and coherent preparations for selected correlators. Here we ask for
the joint law of \emph{all} the products in \eqref{llm:words}.

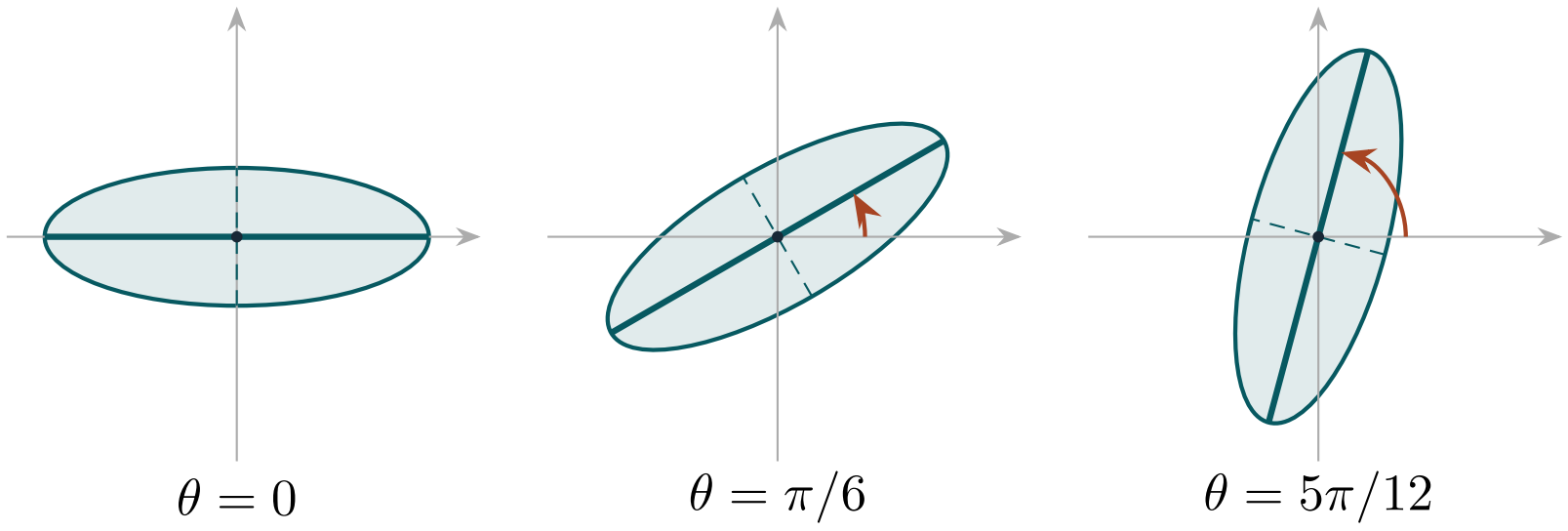
\begin{figure}[htbp]
\centering
\begin{tikzpicture}[font=\small,x=.78cm,y=.78cm,>=Stealth]
\foreach \xx/\ang/\lab in {0/0/0,4.7/30/{\pi/6},9.4/75/{5\pi/12}}{
\begin{scope}[shift={(\xx,0)}]
\filldraw[fill=accent!12,draw=accent,thick,rotate=\ang] (0,0) ellipse (1.67 and .5988);
\draw[gray!65,thin,->] (-2,0)--(2.12,0);
\draw[gray!65,thin,->] (0,-1.95)--(0,2);
\draw[accent,very thick,rotate=\ang] (-1.67,0)--(1.67,0);
\draw[accent,thin,densely dashed,rotate=\ang] (0,-.5988)--(0,.5988);
\ifnum\ang>0
\draw[ochre,thick,->] (.76,0) arc (0:\ang:.76);
\fi
\fill[ink] (0,0) circle(1.1pt);
\node at (0,-2.26) {$\theta=\lab$};
\end{scope}}
\end{tikzpicture}
\caption{Three orientations of the same ellipse in the $w$-plane.
The solid diameter marks the major axis. For $\Psi_N$ the orientations
belong to one limiting state. For $\Xi_N$ they label distinct
subsequential limits.}\label{fig:axes}
\end{figure}

\begin{proposition}[Uniform orientation at fixed charge]\label{llm:ellipse}
For the ellipses $D_\theta$ with semiaxes $e^r,e^{-r}$,
the full sequence $\Psi_N$ satisfies \eqref{llm:words} with
\begin{equation}\label{llm:circle}
 \mathcal P_{\rm ell}=\int_0^\pi\delta_{u_\theta}\frac{d\theta}{\pi}.
\end{equation}
\end{proposition}
\noindent
Each point mass $\delta_{u_\theta}$ specifies an entire droplet.
The one-particle distribution is uniform inside it. The angle of
the major axis is itself uniform on $[0,\pi)$ (Figure~\ref{fig:axes}).
For example, without averaging over ranks,
\begin{equation}\label{llm:operational}
 \lim_N\langle Q_N(a)Q_N(a')\rangle_{\Psi_N}
 =\frac1\pi\int_0^\pi
     \left(\int_{D_\theta}a\,d\nu\right)
     \left(\int_{D_\theta}a'\,d\nu\right)d\theta .
\end{equation}

\paragraph{Idea of the proof.}
Why must the droplets be ellipses? Any subsequential
law is rotation invariant, and \eqref{llm:energy} fixes
$m_{\rm rad}=1/2+\lambda$ almost surely. Nevertheless, the circular annulus
$\lambda\le |w|^2\le1+\lambda$ also satisfies both conditions.
The distinction is in the quadrupole fluctuations. 

For every mass-one filling with $0\le u\le1$ and finite second moment,
\begin{equation}\label{llm:det}
 m_{\rm rad}^2-|M_2|^2
 =\det\!\left(\int zz^{\mathsf T}u\,d\nu\right)
 \geq\frac14,
\end{equation}
with equality precisely for centered filled ellipses, including the disk.
Thus $|M_2|^2\leq(1/2+\lambda)^2-1/4=q^2$. The microscopic calculation
in Appendix~\ref{app:ellipse} gives
\[
 \int |M_2(u)|^2\,d\mathcal P(u)
 =\lim_{\ell\to\infty}
 \big\langle Q_{N_\ell}(w^2)Q_{N_\ell}(\bar w^2)\big\rangle_{\Psi_{N_\ell}}
 =q^2 .
\]
Since the average reaches the upper bound, almost every filling
saturates \eqref{llm:det}. The radial moment fixes the semiaxes
and rotation invariance makes the orientation uniform. Every
subsequential law is therefore the same, proving convergence of
the full sequence.

\subsection{A moving ellipse and a test with two copies}\label{llm:move}

Recall the wave packet in Section~\ref{sec:intro} with center
$\sin(\log(1/h))$. We now make the major axis move in the same way. The essential
change is to keep the relative phases between different charges.
First squeeze the filled sea along a fixed axis.
With $c_i$ the oscillator annihilation operator on the $i$th
particle coordinate, set
\[
 K_+=\tfrac12\sum_i(c_i^\dagger)^2,\qquad K_-=K_+^\dagger .
\]
In the holomorphic representation $K_+$ acts as $\Tr Z^2/2$.
The squeeze stretches one coordinate by $e^r$ and contracts the
other by $e^{-r}$. The resulting state has the expansion
\[
 e^{r(K_+-K_-)}\Omega_N
 \propto\sum_{j=0}^\infty
 \frac{(\tfrac12\tanh r)^j}{j!}
 (\Tr Z^2)^j\Omega_N .
\]
The $j$th term has charge $2j$. Projecting onto $J=2k_N$ and
normalizing recovers $\Psi_N$ in \eqref{llm:phi}.

Now retain all terms and give each a phase according to the same
rule at every rank,
\begin{equation}\label{llm:xi}
 \Xi_N=e^{i\gamma f(J/2)}e^{r(K_+-K_-)}\Omega_N,\qquad
 f(x)=x\log x,\quad f(0)=0,\qquad
 \gamma\in\R\setminus\{0\}.
\end{equation}
Each charge sector $J=2j$ acquires a phase $e^{i\gamma f(j)}$, leaving its probability unchanged. In $\Xi_N$,
\[
 \big\langle J/N^2\big\rangle=\lambda,\qquad
 \Var(J/N^2)=\frac{2q^2}{N^2}.
\]
Thus the scaled charge concentrates at the same value as for $\Psi_N$.
The quadrupole $Q_N(w^2)=2K_-/N^2$ lowers the charge by two units.
Its expectation probes the phase difference between the terms
$j+1$ and $j$. For typical $j$ near $\lambda N^2/2$,
\[
 \gamma[f(j+1)-f(j)]\simeq\gamma(1+\log j)\simeq
 \varphi_N:=\gamma[1+\log(\lambda N^2/2)].
\]
More precisely, Appendix~\ref{app:phase} shows that
\begin{equation}\label{llm:locking}
 \big\|\big(Q_N(w^2)-q e^{i\varphi_N}\big)\Xi_N\big\|^2
 \longrightarrow0 .
\end{equation}
Along a subsequence with $\varphi_N\to\varphi$ modulo $2\pi$,
the moment correspondence gives
\[
 \int |M_2(u)-qe^{i\varphi}|^2\,d\mathcal P(u)=0.
\]
Together with $m_{\rm rad}=1/2+\lambda$ almost surely, this again
saturates \eqref{llm:det}. Now the phase fixes the major axis as well,
so $\mathcal P=\delta_{u_{\varphi/2}}$.

Since $\varphi_N=2\gamma\log N+\varphi_1$, the phase makes infinitely
many turns, while its increment $2\gamma\log(1+1/N)$ tends to zero.
It therefore passes arbitrarily close to every angle on successive
turns. For $\gamma=1/2$, choosing axes to absorb $\varphi_1$ gives
$\Im\langle Q_N(w^2)\rangle_{\Xi_N}/q=\sin(\log N)+o(1)$,
the motion of the packet center at $h=1/N$.

Let $\eta_\theta$ denote the state with filling $u_\theta$ and
$\eta_{\rm ell}$ the fixed-charge limit. On the shape algebra,
\begin{equation}\label{llm:levels}
 K_\Psi=\{\eta_{\rm ell}\},\qquad
 K_\Xi=\{\eta_\theta:0\le\theta<\pi\},\qquad
 \eta_{\rm ell}=\int_0^\pi\eta_\theta\,\frac{d\theta}{\pi}.
\end{equation}
\[
 \boxed{\text{The same mixed state can arise at two different levels of probability.}}
\]
For $\Psi_N$ the uniform angle is internal to one limiting state.
For $\Xi_N$ the full sequence fails to converge. Every angle is
accessible, but assigning uniform weights requires a selection rule.

\paragraph{What two copies distinguish.}\label{llm:joint}
To measure the orientation with bounded observables, choose a smooth
radial cutoff $\chi$ equal to one on $|w|\le e^r$ and zero outside
a larger disk. This leaves the quadrupole of every ellipse unchanged.
Write $A_N$ and $B_N$ for the real and imaginary parts of the normalized quadrupole,
\[
 A_N+iB_N=Q_N(\chi w^2/q),\qquad
 \eta_\theta(A)=\cos 2\theta,\quad \eta_\theta(B)=\sin 2\theta .
\]
Under \eqref{eq:target}, $\langle A^2\rangle_1$ averages $\eta(A^2)$, whereas
$\langle A\,A\rangle_2$ averages $\eta(A)^2$. For $\Psi_N$ the mean of $\cos2\theta$
is zero and its mean square is $1/2$. For $\Xi_N$ each limiting state
has a definite angle shared by both copies.

\begin{center}
\renewcommand{\arraystretch}{1.18}
\begin{tabular}{@{}lccc@{}}
\toprule
Preparation and law on limits & $\langle A^2\rangle_1$ & $\langle A\,A\rangle_2$ & $\langle A\,A\rangle_2+\langle B\,B\rangle_2$\\
\midrule
Fixed charge $\Psi_N$, unique limit & $1/2$ & $0$ & $0$\\
Moving axis $\Xi_N$, uniform law & $1/2$ & $1/2$ & $1$\\
\bottomrule
\end{tabular}
\end{center}

The last column measures the relative orientation. On two ellipses
$A\otimes A+B\otimes B$ gives $\cos(2\theta_1-2\theta_2)$.
For $\Xi_N$ the two angles agree in every accessible state, so the
answer is one for \emph{any} weights. Equivalently, at a common rank,
\begin{equation}\label{llm:relative}
 \lim_{N\to\infty}\big(\langle A_N\rangle^2+\langle B_N\rangle^2\big)=
 \begin{cases}0&\text{in }\Psi_N,\\1&\text{in }\Xi_N.\end{cases}
\end{equation}
This is a full two-copy moment. For $\Xi_N$ the sum of the two
connected amplitudes is $1-|\langle A\rangle_1+i\langle B\rangle_1|^2$ and can depend on the weights.

\paragraph{A symmetry test in gravity.}
For $\Psi_N$ a quarter-turn of the first copy preserves its density
matrix and reverses the signs of both $A$ and $B$. If the bulk
action, boundary conditions, measure and integration cycle admit this
change of variables, then $\langle A\,A\rangle_2=\langle B\,B\rangle_2=0$.
Rotating both copies together leaves each product unchanged.

For $\Xi_N$ the same quarter-turn multiplies each component of charge
$2j$ by $(-1)^j$, changing the relative phases. By \eqref{llm:relative},
Conjecture~\ref{conj:gpi} predicts $\langle A\,A\rangle_2+\langle B\,B\rangle_2=1$ for any weights.
Deriving this value and the weights from the Euclidean gravitational
path integral remains open.

\section{Nonconverging quantum states with a common semiclassical geometry}\label{sec:pets}

In Section~\ref{sec:llm}, different subsequences of the moving ellipse
can be distinguished by the orientation of the droplet. Can two
subsequences still give different quantum states when the droplet
has a unique limit?

A heavy operator opens a hole in the Fermi sea and its adjoint
closes it. Between the insertions the limiting droplet is the
same annulus at even and odd ranks. Yet a measurement on either
exterior tells us with certainty whether $N$ was even or odd.
The reason is simple. A single unit of charge has a negligible effect
on the size of a macroscopic droplet, but it reverses charge parity.

\subsection{An even-charge projection between two determinant insertions}

Work in the half-BPS sector of the $U(N)$ theory, where the
Hamiltonian with the vacuum energy subtracted is $H=J$.
One copy of the partially entangled thermal state (PETS) has two
exteriors, $L$ and $R$. Cutting the Euclidean preparation open gives
a matrix $M_N$. Its two indices label the states on the two exteriors,
\begin{equation}\label{eq:open}
 \ket{\widehat\Psi_{N,LR}}=\sum_{i,j}(M_N)_{ij}\ket i_L\ket{\bar j}_R,
 \qquad
 \|\widehat\Psi_{N,LR}\|^2=\Tr(M_N M_N^\dagger).
\end{equation}
The bar denotes the conjugate Hilbert space. Dividing by the norm
gives $\ket{\Psi_{N,LR}}$. Fix $\tau>0$ and use the same prescription
at every rank,
\begin{equation}\label{eq:detprep}
 M_N=e^{-2J}D_N^\dagger
 \underbrace{e^{-\tau J}P_+}_{\text{intermediate interval}}
 D_N e^{-2J},\qquad
 D_N=(\det Z)^N,\qquad P_+=\tfrac12(\id+e^{i\pi J}).
\end{equation}
Read the preparation from right to left. The two exterior intervals
each have Euclidean length $2$. The projector $P_+$ retains only
even charges during the interval of length $\tau$.

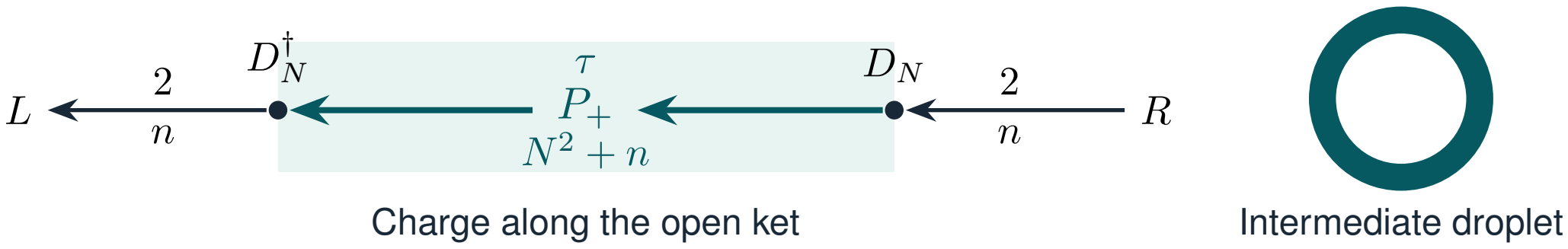
\begin{center}
\begin{tikzpicture}[font=\small,>=Stealth]
 \fill[soft] (2,-.54) rectangle (7.35,.59);
 \draw[ink,line width=1pt,<-] (0,0)--(1.90,0);
 \draw[accent,line width=1.5pt,<-] (2.10,0)--(4.21,0);
 \draw[accent,line width=1.5pt,<-] (5.12,0)--(7.25,0);
 \draw[ink,line width=1pt,<-] (7.45,0)--(9.35,0);
 \node[text=accent,font=\normalsize] at (4.67,.015) {$P_+$};
 \foreach \x in {2,7.35}{\fill[ink] (\x,0) circle (2.3pt);}
 \node[above=3pt] at (2,0) {$D_N^\dagger$};
 \node[above=3pt] at (7.35,0) {$D_N$};
 \node[above] at (1,0) {$2$};
 \node[above] at (8.35,0) {$2$};
 \node[text=accent] at (4.67,.40) {$\tau$};
 \node[below] at (1,0) {$n$};
 \node[below] at (8.35,0) {$n$};
 \node[text=accent] at (4.67,-.35) {$N^2+n$};
 \node[left] at (0,0) {$L$};
 \node[right] at (9.35,0) {$R$};
 \node[font=\footnotesize\sffamily,text=ink] at (4.67,-1.00) {Charge along the open ket};
 \begin{scope}[shift={(11.75,.10)}]
 \fill[accent,even odd rule] (0,0) circle (.80) (0,0) circle (.56569);
 \node[font=\footnotesize\sffamily,text=ink] at (0,-1.10) {Intermediate droplet};
 \end{scope}
\end{tikzpicture}
\end{center}

\paragraph{Why an annulus?}
Recall that a Schur state $\ket R$ with row lengths $R_i$ occupies
levels $n_i=N-i+R_i$. Multiplication by $\det Z$ adds a column of
height $N$ to the diagram. Thus $D_N$ adds $N$ boxes to \emph{each}
row, including the empty rows. Write $B=(N^N)$ for the resulting
square added to $R$. Every fermion moves up $N$ levels.

For the exterior vacuum the occupied levels therefore change from
$0,\ldots,N-1$ to $N,\ldots,2N-1$. In the rescaled LLM plane this
leaves a hole at the center and fills $1\le |w|^2<2$
\cite{llmLLM,deMello}. Adding a fixed number $n=|R|$ of boxes
changes at most $n$ occupied levels. These excitations leave the
limiting annulus unchanged.

\paragraph{Why does the exterior parity alternate?}
The charge rises from $n$ to $N^2+n$. In $P_+$ the identity
contributes $1$ and the rotation contributes $e^{i\pi(N^2+n)}$.
Since $N^2$ has the parity of $N$,
\begin{equation}\label{eq:parityselection}
 P_+\ket{B+R}
 =\tfrac12\big[1+(-1)^N(-1)^n\big]\ket{B+R}.
\end{equation}
At even $N$ the exterior vacuum passes and the one-box state is
removed. At odd $N$ the reverse happens. The adjoint $D_N^\dagger$
returns each surviving diagram to $R$, with a coefficient computed
below. The exterior charge $n$ must therefore have the parity of $N$.

Let $J_L=J\otimes\id$. Measuring $P=(-1)^{J_L}$ on the left gives
\[
 P\ket{\Psi_{N,LR}}=(-1)^N\ket{\Psi_{N,LR}} .
\]
Parity alone rules out convergence. For a related PETS example see
\cite[Sec.~5]{Bahiru}.

\subsection{The two limiting exterior states}

Parity already proves nonconvergence. To show that there are exactly
two limits, we also need the relative amplitudes of all diagrams of a
given parity. The calculation below has a simple outcome. Once the
rank is large, each additional box contributes the same amplitude
factor to a surviving diagram.

\paragraph{The amplitude of a diagram.}
Write $f_R$ for the squared norm of the Schur state
$\chi_R(Z)\ket0$ before normalization. At rank $N$ one has
\[
 f_R=\|\chi_R(Z)\ket0\|^2
     =\prod_{(i,j)\in R}(N-i+j),\qquad
 \ket R=\frac{\chi_R(Z)\ket0}{\sqrt{f_R}} .
\]
Here $(i,j)$ denotes row $i$, column $j$ \cite[Eq.~(4.5)]{llmCJR}.
Using $D_N\chi_R(Z)=\chi_{B+R}(Z)$ gives
\[
 D_N\ket R=\sqrt{\frac{f_{B+R}}{f_R}}\,\ket{B+R},
 \qquad
 D_N^\dagger\ket{B+R}=\sqrt{\frac{f_{B+R}}{f_R}}\,\ket R .
\]
The two insertions contribute $f_{B+R}/f_R$, and the three
intervals give $e^{-2n}e^{-\tau(N^2+n)}e^{-2n}$.

Remove the common factor $e^{-\tau N^2}f_B$ from the unnormalized
ket. Writing $a=4+\tau$ and $\ket{R\bar R}=\ket R_L\ket{\bar R}_R$,
we obtain
\begin{equation}\label{eq:gN}
 \begin{aligned}
 v_N&=\sum_{\substack{\ell(R)\le N\\ |R|\equiv N\ (\mathrm{mod}\ 2)}}
       e^{-a|R|}g_N(R)\ket{R\bar R},\\
 g_N(R)&=\frac{f_{B+R}}{f_Bf_R}
 =\prod_{(i,j)\in R}\left(1+\frac{N}{N-i+j}\right).
 \end{aligned}
\end{equation}
Here $\ell(R)$ counts the nonempty rows. The product follows
because each box $(i,j)$ of $R$ sits at $(i,N+j)$ in $B+R$.
For fixed $R$ each factor tends to $2$, so the amplitude of a
surviving diagram tends to $(2e^{-a})^{|R|}$.

\paragraph{Comparing different ranks.}
Consider the diagram $R=(2,1)$. At rank three the row lengths are
$(2,1,0)$ and at rank five they are $(2,1,0,0,0)$. In both cases
the highest fermion moves up two levels and the next highest moves
up one, relative to the filled sea at that rank. We compare the
amplitudes of these two states by giving them the same label $(2,1)$.

More precisely, take a common Hilbert space with one orthonormal
vector $\ket{R\bar R}$ for each finite Young diagram. At rank $N$
assign coefficient zero to diagrams with more than $N$ rows.
This identifies the subspaces used in \eqref{eq:gN} and suffices
to compare the kets in norm. On this space fix the unital
$C^*$-algebra generated by $P$ and the matrix units
$\ket{R\bar R}\bra{S\bar S}$. It contains $e^{-sJ_L}$ for $s>0$,
since truncating to finitely many charge levels approximates this
operator in norm.

\paragraph{Taking the limit.}
Put $x=4e^{-2a}$. A surviving diagram with $n$ boxes contributes
$x^n$ to the limiting squared norm before normalization. Summing
over diagrams of even or odd size gives
\[
 \Zc(y)=\sum_R y^{|R|}=\prod_{m\ge1}(1-y^m)^{-1},
 \qquad
 \Zc_\pm(y)=\tfrac12\big[\Zc(y)\pm\Zc(-y)\big].
\]

\begin{theorem}\label{thm:det}
Along even and odd ranks the normalized kets converge in norm,
respectively, to
\begin{equation}\label{eq:tworays}
 \ket{\psi_\pm}=\Zc_\pm(x)^{-1/2}
 \sum_{(-1)^{|R|}=\pm1}x^{|R|/2}\ket{R\bar R}.
\end{equation}
Every fixed moment of the exterior charge converges on each
subsequence. The associated vector states $\omega_\pm$ exhaust
$K_{\Psi_{LR}}$. On both subsequences the intermediate filling
concentrates on the annulus $1\le |w|^2<2$.
\end{theorem}

Here the intermediate filling is measured between $D_N$ and
$D_N^\dagger$ in the norm of the open ket. Contracting the exterior
states leaves a probability distribution on diagrams $B+R$.

Convergence of each coefficient alone would allow probability to
escape to diagrams whose size grows with $N$. Appendix~\ref{app:detbounds} proves $g_N(R)\le 4^{|R|}$.
The Euclidean damping then makes the large-charge tail uniformly
small. This justifies taking the limit in the sum and extends the
annulus argument from fixed diagrams to the entire preparation.
Omitting $P_+$ restores a single limit containing both parities.
With $P_+$ in place, even a detector insensitive to the free trace
oscillator distinguishes the two states
(Appendix~\ref{app:traceless}).

\subsection{What remains to be determined by gravity?}

The microscopic calculation establishes the existence of two
distinct subsequential limits and explains how they arise
through interference. What remains undetermined is the
probability that gravity assigns to each of them.

\paragraph{Interference at fixed rank.}
Let $M_N(\alpha)$ denote the preparation in
\eqref{eq:detprep} with $P_+$ replaced by the charge
rotation $e^{i\alpha J}$. Then
\[
 M_N=\frac12\big[M_N(0)+M_N(\pi)\big].
\]
Since the determinant insertion raises the charge by $N^2$,
\[
 M_N(\pi)=e^{i\pi N^2}M_N(0)e^{i\pi J}.
\]
On an incoming state of charge $n$, the relative phase
between the two contributions is therefore
\[
 e^{i\pi(N^2+n)}=(-1)^N(-1)^n.
\]
Although adding a single box changes the scaled intermediate
charge by only $1/N^2$, it reverses this phase.
Such information is invisible to the leading classical
droplet but determines whether the two amplitudes interfere
constructively or destructively.

It is important to distinguish the two contributions
$M_N(0)$ and $M_N(\pi)$ from the two limiting states
$\omega_+$ and $\omega_-$. Both twist contributions
participate in producing \emph{each} subsequential limit.
At even ranks their interference retains the even exterior
states, while at odd ranks it retains the odd ones.

Consequently, the equal coefficients in the projector
$P_+$ provide no reason to assign equal probabilities
to the two limiting states. In the language of
Conjecture~\ref{conj:gpi}, the gravitational metastate
must take the form
\[
 \nug=p\,\delta_{\omega_+}+(1-p)\,\delta_{\omega_-},
 \qquad 0\leq p\leq1.
\]
Determining $p$ requires an additional selection principle.

\paragraph{The gravitational interpretation.}
For a fixed intermediate charge $N^2+n$, the angular
rotation contributes a phase $e^{i\alpha(N^2+n)}$.
With the convention $e^{-I_E}$ we can express this factor
as a shift of the action in that charge sector,
\[
 I_E^{(\alpha)}-I_E^{(0)}
 =-i\alpha(N^2+n)\pmod{2\pi i}.
\]
This equation rewrites the exact charge phase. Deriving it from
a ten-dimensional Euclidean solution would require a bulk calculation.
It suggests how information invisible in the leading classical
geometry could survive in a semiclassical phase.

The common annulus established above describes the
intermediate \emph{Lorentzian} LLM geometry.
A Euclidean gravitational calculation would also have
to implement the restriction to the half-BPS sector
and account for the charge jumps
$n\to n+N^2\to n$ at the two determinant insertions.
Which Euclidean fillings contribute, and how gravity
might select a probability law on the limiting states,
remain open questions.

\paragraph{A two-copy prediction independent of the weights.}
Even without knowing $p$, the microscopic calculation
constrains the gravitational replica amplitudes.
Since $\omega_\pm(P)=\pm1$, the conjecture gives
\begin{equation}\label{eq:parity}
 \langle P\rangle_1=2p-1,\qquad
 \langle P\,P\rangle_2=1,\qquad
 \langle P\,P\rangle_2-\langle P\rangle_1^2=4p(1-p).
\end{equation}
In particular, the two-copy prediction $\langle P\,P\rangle_2=1$
holds for every choice of gravitational weights.
Preparing the mean state independently on each copy
would instead give $\langle P\,P\rangle_2=(2p-1)^2$.

This example illustrates a general feature of our
conjecture. The microscopic theory determines which
limiting states are accessible and thereby constrains
the gravitational replica amplitudes, even when the
probabilities assigned to these states remain unknown.

\section{Filters and the selection of probability laws}
\label{sec:trace}

The parity sequence $(-1)^N$ has no limit, but its square is always
one. Suppose a prescription assigns zero to the oscillating sequence.
Should it also assign zero to the square? Doing so would discard a
prediction that is exact at every rank. This is the simplest reason to
ask how a filter acts on products.

\subsection{A leading-order realization of Liu's filter}
\label{sec:leadfilter}

A closely related question arises in Liu's proposal
for understanding Euclidean wormholes
\cite{LiuFilter,LiuOrbit}. Motivated in part by the
Gutzwiller trace formula \cite{Gutz} and the role of
correlated periodic orbits in quantum chaos
\cite{Berry,Sieber}, Liu proposes that the gravitational
path integral acts as a filter on boundary quantities
that vary erratically with $N$.

A central observation is that an operation which removes
rapid oscillations from individual quantities may retain
information about their correlations.
This is reminiscent of the opening example of
Section~\ref{sec:intro}, where $u_h\rightharpoonup0$
while $u_h\overline{u_h}=1$.

In Liu's proposal \cite{LiuFilter,LiuOrbit}, a filter
$\mathcal F$ extracts the smooth part of a boundary quantity
$Z$, leaving an erratic component
\[
 Z^{\rm err}=Z-\mathcal F(Z).
\]
The filter removes the erratic component of an individual
quantity, while products of erratic components may survive.
Under the projection property and linearity over smooth
coefficients,
\[
 \mathcal F(Z_1Z_2)-\mathcal F(Z_1)\mathcal F(Z_2)
 =\mathcal F(Z_1^{\rm err}Z_2^{\rm err}).
\]
Liu proposes that the right-hand side captures the
contribution of wormholes connecting the two boundaries.

\paragraph{A filter induced by a probability law.}
For bounded observables, a law $\nu$ on $K_\Psi$ gives a concrete
version of this operation at leading order. Inside the square brackets
we write the quantity to be evaluated at each integer rank $N$,
\begin{equation}\label{eq:leadfilter}
 \mathcal F_{0,\nu}\!\left[\prod_{i=1}^r\omega_N(A_i)\right]
 =\int_{K_\Psi}\prod_{i=1}^r\eta(A_i)\dd\nu(\eta).
\end{equation}
The order of operations matters. For the determinant preparation,
$\mathcal F_{0,\nu}[\omega_N(P)^2]=1$ for every choice of weights.
Squaring the filtered mean gives $(2p-1)^2$.

The filter preserves positivity and agrees with the ordinary limit
whenever that limit exists. Conversely, on the closed algebra generated
by the expectation values and the convergent sequences, every positive
linear filter with these properties comes from a unique law on
$K_\Psi$ (Appendix~\ref{app:lift}). Specifying such a filter and
specifying the law are therefore equivalent problems.

If gravity selects this law, the part of the product that survives
after subtracting the filtered means is exactly the covariance
in \eqref{eq:GPIcovariance},
\begin{equation}\label{eq:metafilter}
 \mathcal F_{0,\nug}\!\left[
 \big(\omega_N(A)-\langle A\rangle_1\big)
 \big(\omega_N(B)-\langle B\rangle_1\big)\right]
 =\langle A\,B\rangle_2-\langle A\rangle_1\langle B\rangle_1 .
\end{equation}
This filter discards all terms tending to zero, including a smooth
$1/N^2$ correction. Section~\ref{sec:melmain} explains what a
Mellin average can retain beyond leading order.

\subsection{Can symmetry determine the probability law?}
\label{sec:rankshift}

Should a filter give the same answer if one starts the sequence
one rank later? For the parity example this would fix the weights.
For the moving ellipse it would leave them completely free.
In this subsection write $\mathcal F_0$ for the leading filter.

\paragraph{The determinant preparation.}
Suppose that the leading filter extends to a shift-invariant
mean on bounded sequences, so that
\[
 \mathcal F_0(f(N+1))=\mathcal F_0(f(N)).
\]
For the parity observable, shifting the rank by one exchanges
the two subsequences. Consequently,
\[
 \mathcal F_0((-1)^N)
 =\mathcal F_0((-1)^{N+1})
 =-\mathcal F_0((-1)^N).
\]
Combining this identity with \eqref{eq:parity} gives
\[
 \boxed{
 p=\frac12,\qquad
 \langle P\rangle_1=0,\qquad \langle P\,P\rangle_2=1.
 }
\]
Thus the two parities would receive equal weight.
Whether gravity satisfies this additional requirement
remains a physical question.

\paragraph{The moving ellipse.}
The quadrupole phase of the moving ellipse satisfies
\[
 \varphi_N=\varphi_1+2\gamma\log N.
\]
A shift by one rank produces a vanishing change,
\[
 \varphi_{N+1}-\varphi_N
 =2\gamma\log(1+1/N)\longrightarrow0.
\]
Indeed, the phase remains nearly constant over
$\lfloor\sqrt N\rfloor$ consecutive ranks.
By choosing increasingly long intervals on which the phase
approaches a prescribed angle, one can construct a
shift-invariant mean concentrated at that angle.
Every probability law on the circle is therefore compatible
with shift invariance (Appendix~\ref{app:lift}).

A multiplicative change of rank, however, produces a finite
rotation,
\[
 N\longmapsto kN,\qquad
 \varphi_{kN}-\varphi_N=2\gamma\log k.
\]
If this rotation is an irrational multiple of $2\pi$,
invariance under it uniquely selects the uniform probability
measure on the circle.

The domain of the invariance requirement matters.
Shift invariance and invariance under doubling cannot both
hold on all bounded sequences, since
\[
 (-1)^{2N}=1,\qquad
 \mathcal F_0((-1)^N)=0
\]
under shift invariance.

These two examples illustrate the importance of the scale
on which the microscopic data vary. The determinant parity
changes on an additive scale, whereas the orientation of
the moving ellipse changes on a logarithmic scale.
A symmetry that determines the probability law in one
example may impose no restriction in another.

Can the underlying dynamics itself identify the appropriate
scale of sampling? Section~\ref{sec:fluid} examines this
question in turbulent transport, where a hierarchy of
stirring scales suggests a particular way of sampling
vanishing molecular diffusivities.

\section{Vanishing diffusivity and the selection of a probability law}\label{sec:fluid}

Imagine stirring a dye and measuring its concentration in a small
region at a fixed time. Keep the stirring motion, the initial pattern
and the detector fixed. Vary only the molecular diffusivity $\kappa$,
which controls how quickly the dye spreads relative to the moving fluid.
Can the reading still depend on the precise value of $\kappa$ when
diffusion is arbitrarily weak?

In the model of Armstrong and Vicol \cite{AV} it can. The same
experiment has a whole interval of possible limiting readings.
To predict how often each occurs we also need to know how the
diffusivities are sampled. This is the same question that arose
for system size in spin glasses and for rank in holography.

\subsection{One stirring motion, several limiting evolutions}\label{sec:av}

The dye is a \emph{passive scalar}. It moves with the fluid without
affecting its prescribed velocity $u$. On a periodic domain of unit
volume the concentration relative to its spatial mean obeys
\[
 \partial_t\theta^\kappa+u\cdot\nabla\theta^\kappa
 =\kappa\Delta\theta^\kappa,\qquad
 \nabla\cdot u=0,\qquad \theta^\kappa(0)=f .
\]
Each $\kappa>0$ gives a unique evolution. Stirring stretches the dye
into thin filaments. Diffusion across these filaments reduces the
contrast between light and dark regions. The loss of spatial variance is
\begin{equation}\label{e:energy10}
 \|f\|_2^2-\|\theta^\kappa(t)\|_2^2
 =2\kappa\int_0^t\|\nabla\theta^\kappa(s)\|_2^2\dd s .
\end{equation}
Why might this loss remain finite and positive as $\kappa$ decreases?
Armstrong and Vicol build a velocity field from alternating shears
at successively finer scales. These shears create gradients large
enough to compensate for the small factor $\kappa$ along a sequence
tending to zero \cite[Theorem~1.1]{AV}. This persistence of a loss
of contrast is called \emph{anomalous dissipation} of scalar variance.

A separate result concerns the pattern that remains. For suitable
fixed initial data, Armstrong and Vicol \cite[Proposition~5.5]{AV}
find two sequences of diffusivities tending to zero such that
\begin{equation}\label{e:branches10}
 \theta^{\kappa_m^{(1)}}\longrightarrow\Theta_1,\qquad
 \theta^{\kappa_m^{(2)}}\longrightarrow\Theta_2,\qquad
 \Theta_1\ne\Theta_2 .
\end{equation}
Both limits solve the same transport equation with $\kappa=0$ in
the weak sense. Both are reached by varying $\kappa$ alone.%
\footnote{In general, only some weak solutions may be accessible.
For a flat vortex sheet, two layers sliding in opposite directions,
the two-dimensional Euler equations admit infinitely many weak
solutions satisfying the energy inequality \cite{SzekelyhidiVS}.
With the same initial data the Navier--Stokes shear simply diffuses,
so sending the viscosity to zero selects the stationary sheet.
Bardos, Titi and Wiedemann \cite{BTW} give a three-dimensional
example.}
Choose a time $t_*$ and a smooth weight $g$ localized in a region
where the patterns differ. Then the detector
$L(\Theta)=\int g(x)\Theta(t_*,x)\dd x$ gives different readings
for $\Theta_1$ and $\Theta_2$.

Why does this give a whole interval of readings? As we tune
$\kappa$ continuously between two small values, the reading must
pass through every intermediate value. Moreover, a small
\emph{relative} change in $\kappa$ produces only a small change
in the whole pattern. Even restricting $\kappa$ to $1/N$ therefore
preserves all the limits.

To make this precise, let $K_f$ collect the limiting evolutions as
$\kappa\downarrow0$. Convergence means that the readings of every
fixed $L^2$ detector converge uniformly in time.
\begin{proposition}\label{pr:cont}
For $f\in L^2$ and bounded incompressible $u$ on $[0,1]\times\T^d$,
the evolutions with $0<\kappa\le1$ have compact closure in this
topology. The set $K_f$ is compact and connected. Any grid
$\kappa_N\downarrow0$ with $\kappa_{N+1}/\kappa_N\to1$ gives
the same $K_f$.
\end{proposition}
Appendix~\ref{app:cont10} gives the estimate behind the result.
Knowing the accessible limits still leaves their weights open.

\subsection{Which diffusivities should receive weight?}\label{sec:selection}

Draw $\kappa$ from a distribution $P_\epsilon$ on $(0,1]$ concentrating near
zero as $\epsilon\downarrow0$. Each draw gives a complete history
of the dye. If the distribution of these histories converges along
a subsequence to $\nu$, then $\nu$ is supported on $K_f$. For any
continuous function $F$ of the detector reading,
\begin{equation}\label{e:push10}
 \lim_{j\to\infty}\int F\bigl(L(\theta^\kappa)\bigr)
                 \,P_{\epsilon_j}(\dd\kappa)
 =\int_{K_f}F\bigl(L(\Theta)\bigr)\dd\nu(\Theta).
\end{equation}
Ruffenach, Simonnet and Valade (RSV) \cite{RSV,RSVmeasure}
give a sampling rule for the Armstrong--Vicol model under which
the distribution converges to a single law with more than one
possible evolution. They call this \emph{strong Eulerian spontaneous
stochasticity}.

As in the spin-glass experiment, compare two copies sharing a draw
of $\kappa$ with two copies drawing independently. The difference
between their mean products tends to
\begin{equation}\label{e:rep10}
 \int_{K_f}L(\Theta)^2\dd\nu(\Theta)
 -\left(\int_{K_f}L(\Theta)\dd\nu(\Theta)\right)^2=\Var_\nu L .
\end{equation}
This is the analogue of \eqref{eq:GPIcovariance}. It measures variation
\emph{between} evolutions. Equation~\eqref{e:energy10} measures the
loss of contrast \emph{within} one evolution.

\paragraph{Why the stirring scales matter.}\label{sec:scales10}
Each finer shear comes with a characteristic diffusivity $b_m$.
The two sequences in \eqref{e:branches10} follow the same succession
of scales. At each step their diffusivities differ by at most a
factor of two \cite[Eq.~(5.123)]{AV}. Choosing a scale alone
therefore leaves room for different outcomes.

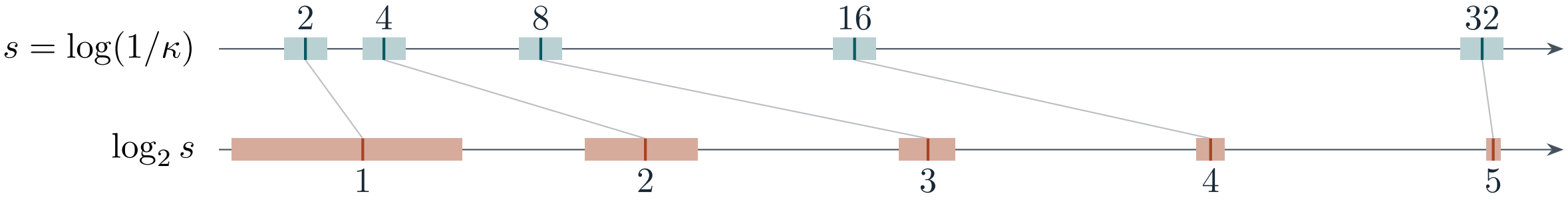
\begin{figure}[htbp]
\centering
\begin{tikzpicture}[x=1cm,y=1cm,>=Stealth,font=\small]
\node[anchor=east] at (2.18,1.00) {$s=\log(1/\kappa)$};
\node[anchor=east] at (2.18,0) {$\log_2 s$};
\draw[->,thin,ink!80] (2.28,1.00)--(15.65,1.00);
\draw[->,thin,ink!80] (2.28,0)--(15.65,0);
\foreach \s/\m in {2/1,4/2,8/3,16/4,32/5}{
  \pgfmathsetmacro{\toppos}{2.36+.39*\s}
  \pgfmathsetmacro{\botpos}{3.71+2.81*(\m-1)}
  \pgfmathsetmacro{\lo}{\botpos+2.81*ln(1-.55/\s)/ln(2)}
  \pgfmathsetmacro{\hi}{\botpos+2.81*ln(1+.55/\s)/ln(2)}
  \draw[thin,ink!30] (\toppos,.89)--(\botpos,.11);
  \fill[accent!28] ({\toppos-.2145},.89) rectangle ({\toppos+.2145},1.11);
  \draw[thick,accent] (\toppos,.89)--(\toppos,1.11)
    node[above,text=ink,inner sep=2pt] {$\s$};
  \fill[ochre!45] (\lo,-.11) rectangle (\hi,.11);
  \draw[thick,ochre] (\botpos,.11)--(\botpos,-.11)
    node[below,text=ink,inner sep=2pt] {$\m$};
}
\end{tikzpicture}
\caption{Five stirring scales in the example $b_m=\exp(-2^m)$.
Each shaded band covers the same range of ratios $\kappa/b_m$.
On the lower axis the marks are equally spaced, while the bands
around them shrink.}\label{fig:bands10}
\end{figure}

The scales are very far apart. For some $C>0$ and $q>1$,
\begin{equation}\label{e:super10}
 s_m=\log(1/b_m)=Cq^m+o(1),\qquad
 \log s_m=m\log q+\log C+o(1).
\end{equation}
Thus a second logarithm makes the marks for successive scales
nearly equally spaced. A band of diffusivities within fixed
ratios of $b_m$, however, shrinks on that axis
(Figure~\ref{fig:bands10}). Sampling uniformly along the axis
gives the union of these bands vanishing weight. RSV instead select
bands on the double-logarithmic scale and sample locally uniformly
in $\kappa$ within them \cite[Sec.~11]{RSVmeasure}.

A simpler test isolates the role of this last choice. Fix one
scale $m$ and draw $\kappa$ uniformly from a band $[c b_m,d b_m]$.
Choose fixed $0<c<d$ wide enough to include both diffusivities
in \eqref{e:branches10} for all large $m$. Write $r=\kappa/b_m$. Nearby ratios give nearby readings, so each of the two
outcomes has a neighborhood of probability bounded away from zero.
Consequently
\begin{equation}\label{e:bandtest10}
 \liminf_{m\to\infty}\Var_r L(\theta^{b_m r})>0 .
\end{equation}
The fluctuations survive even within a single band. This bound
alone leaves open whether the band distributions converge
(Appendix~\ref{app:bands10}).

\subsection{Why one logarithm suffices for the moving ellipse}
\label{sec:ellscale10}

For the moving ellipse of Section~\ref{llm:move}, every doubling of
$N$ turns the major axis by the same angle. In fact
$\theta_N=\varphi_1/2+\gamma\log N\pmod\pi$. Giving each integer
equal weight puts roughly half the probability in the final doubling
interval $(M/2,M]$. As $M$ grows, this interval follows the rotating
axis. Even the average of $\cos(2\theta_N)$ fails to settle.

The axis rotates at constant speed in $t=\log N$. Sampling $t$
uniformly therefore gives a uniform axis and assigns equal weight
to successive doubling intervals. Since
$\log(N+1)-\log N=1/N+O(N^{-2})$, weights $1/N$ implement this
prescription asymptotically. For every continuous $\pi$-periodic
function $F$, Appendix~\ref{app:grid10} gives
\begin{equation}\label{e:ellmeans10}
 \lim_{M\to\infty}
 \frac{\sum_{N=1}^M N^{-1}F(\theta_N)}
      {\sum_{N=1}^M N^{-1}}
 =\frac1\pi\int_0^\pi F(\theta)\dd\theta .
\end{equation}

This law reproduces all one-copy shape measurements of the
fixed-charge preparation. The distinction returns with two copies.
The normalized quadrupole has expectation $\eta_\theta(A)=\cos(2\theta)$,
so the proposed moment rule gives
\[
 \langle A\,A\rangle_2=
 \begin{cases}
 0, &\text{fixed charge},\\[2pt]
 \displaystyle\frac1\pi\int_0^\pi\cos^2(2\theta)\dd\theta=\frac12,
 &\text{moving axis with logarithmic sampling}.
 \end{cases}
\]
In the first experiment the mean quadrupole vanishes in the only
limiting state. In the second, the copies share a definite axis
before we average over orientations.

\section{Metastates and the leading term of a Mellin average}\label{sec:melmain}

For the moving ellipse in Section~\ref{sec:ellscale10}, sampling the
integer ranks with weights $1/N$ made every orientation equally likely.
The same weight appears in the leading term of the Mellin average of Kudler-Flam and Witten
\cite{KFWmellin}. Under what conditions does their prescription give a
probability law on the subsequential limits of a boundary preparation?

Kudler-Flam and Witten ask whether continuing observables to real rank
could supply enough independent samples between integers to recover the
full gravitational $1/N$ expansion. For the spectral form factor at late
time $T$, their D3-brane and random matrix calculations suggest a
correlation length in rank of order $(NT)^{-1}$
\cite[Eqs.~(3.12)--(3.13) and (4.39)]{KFWmellin}.

\subsection{One probability law for all replica numbers}

Start with a particular measurement. At rank $N$, measuring $A^2$
on one copy gives $\omega_N(A^2)$. The mean product of two measurements
of $A$, one on each of two independent copies at that rank, is
$\omega_N(A)^2$. Write $F(N)$ for the number to be averaged in the
chosen experiment.

Given a continuation $F(x)$ to real $x\geq1$, the Mellin prescription
in the case of simple poles at nonnegative integers reads
\cite[Eqs.~(2.5)--(2.8)]{KFWmellin}
\begin{equation}\label{eq:meldef}
 M_F(s)=\int_1^\infty x^{s-1}F(x)\,\mathrm dx,\qquad
 \mathfrak M[F](N)\sim\sum_{j\geq0}\frac{c_j[F]}{N^j},
 \qquad c_j[F]=-\operatorname*{Res}_{s=j}M_F(s).
\end{equation}
Continuing the data from $N$ to $x$ supplies the integrand.
Analytic continuation in $s$ then gives the residues.

The leading term has a special property. For bounded $F$, we can
obtain it by averaging with positive weights. Set $s=-\epsilon<0$
and $t=\log x$. Whenever the limit exists we write
\begin{equation}\label{e:abel10}
 c_0[F]=\lim_{\epsilon\downarrow0}\epsilon M_F(-\epsilon)
 =\lim_{\epsilon\downarrow0}\int_0^\infty
 F(e^t)\,\epsilon e^{-\epsilon t}\,\mathrm dt .
\end{equation}
At fixed $\epsilon$ one draws $t$ from an exponential distribution
of mean $1/\epsilon$ and evaluates $F$ at $x=e^t$. A simple pole
at zero gives the coefficient in \eqref{eq:meldef}. This probability
interpretation applies to the leading term alone.

To obtain a law on states, the continuations for different
measurements must fit together.
At each real $x\geq1$, assume they are the expectations $\omega_x(A)$
of one state on $\A$. Thus they depend linearly on $A$, are nonnegative
on positive operators and give one for the identity. At $x=N$ they
must reproduce the original microscopic expectations. We assume each
expectation is measurable in $x$ so that we can integrate it.

For $r$ copies draw $x$ once and use it for every factor,
\[
 F(x)=\omega_x(A_1)\cdots\omega_x(A_r).
\]

\begin{proposition}\label{prop:melsupport}
If the limit in \eqref{e:abel10} exists for every such product, there
is a unique probability law $\nu_0$ on the state space $S(\A)$ satisfying
\begin{equation}\label{eq:logsample}
 c_0[F]
 =\lim_{R\to\infty}\frac1{\log R}\int_1^R
    \prod_{i=1}^r\omega_x(A_i)\,\frac{\mathrm dx}{x}
 =\int_{S(\A)}\prod_{i=1}^r\eta(A_i)\,\mathrm d\nu_0(\eta).
\end{equation}
\end{proposition}

Thus one may sample $\log x$ uniformly over a long interval and
record the state at each draw. One copy gives the mean state.
Products reveal how predictions fluctuate among the sampled states.
Appendix~\ref{app:melproof10} gives the proof.

\subsection{Does the law describe states accessible at integer ranks?}

For the Mellin law to satisfy the conjecture's support requirement,
it must give full probability to the limits of the integer sequence,
\begin{equation}\label{eq:meltest}
 \nu_0(K_\Psi)=1 .
\end{equation}
For comparison, sample the integer ranks directly. The corresponding
average of the same experiment is
\[
 \lim_{R\to\infty}
 \frac{\sum_{N\le R}F(N)/N}{\sum_{N\le R}1/N}.
\]
When these limits exist for all products, their law is automatically
supported on $K_\Psi$. In the moving ellipse example, the continuous
phase $\varphi_1+2\gamma\log x$ changes by only $O(1/N)$ on $[N,N+1]$.
Rounding $x$ down preserves the leading moments, since the weight
of this interval is $\log(1+1/N)=1/N+O(N^{-2})$.
Both prescriptions give a uniform axis.

The parity observable $P$ of Section~\ref{sec:pets} illustrates
what can go wrong. Its expectation is $(-1)^N$, so every accessible
state satisfies $\eta(P)^2=1$. On the algebra generated by $P$,
consider the analytic continuation
\[
 \omega_x(P)=\sin\!\left(\tfrac{\pi}{2}3^x\right),\qquad
 \Pr_x(P=\pm1)=\tfrac12\bigl(1\pm \omega_x(P)\bigr).
\]
It agrees at every integer since $3^N\equiv(-1)^N\pmod 4$.
The phase completes a cycle over a rank interval of order $3^{-x}$.
The mean parity is zero under both continuous and integer logarithmic
sampling. Two copies reveal the difference,
\[
 c_0[\omega_x(P)^2]=c_0\!\left[\tfrac12-\tfrac12\cos(\pi 3^x)\right]
 =\tfrac12,\qquad \omega_N(P)^2=1 .
\]
Both oscillatory terms have zero leading coefficient
(Appendix~\ref{app:melproof10}).
No choice of probabilities for the even and odd limits can give
$1/2$ for this product. This trial continuation therefore violates
\eqref{eq:meltest}. It illustrates the limits of analyticity and
rapid oscillation alone. In particular, successive values are
strongly dependent, since $\omega_{x+1}(P)=3\omega_x(P)-4\omega_x(P)^3$.

When \eqref{eq:meltest} holds, the leading Mellin coefficients have
exactly the moment form proposed in \eqref{eq:target}. Higher
coefficients can also record the rate of approach to the limit.
For example, $F(x)$ and $(1+b/x)F(x)$ have the same leading
coefficient. Their $1/N$ coefficients differ by $b\,c_0[F]$ whenever
the expansion \eqref{eq:meldef} exists.

Does a direct gravitational calculation give these same moments?
Before trying to determine the weights, we can test whether the
amplitudes for different numbers of copies are even consistent.

\section{Can an unobserved copy change a gravitational prediction?}\label{sec:gselection}

Prepare two copies and measure the parity of the first. Would the
answer change if we had prepared only one copy? If a single probability
law describes both experiments, the answer must be no,
\[
 \langle P\,\id\rangle_2
 =\int_{K_\Psi}\eta(P)\underbrace{\eta(\id)}_{=1}\,\dd\nug(\eta)
 =\langle P\rangle_1 .
\]
In a Euclidean path integral, however, the extra copy is still present.
Even with no measurement it contributes its squared norm.
\emph{If that norm depends on the state, it can change the relative
weights of the states seen by the first copy.}

\subsection{How an extra copy can favor even parity}\label{sec:sewingtest}

Return to the determinant preparation of Section~\ref{sec:pets}.
Suppose the two limits $\ket{\psi_+}$ and $\ket{\psi_-}$ have
probabilities $p$ and $1-p$, with $0<p<1$. Now lengthen the Euclidean
evolution on the left by $s/2$ on the ket and $s/2$ on the bra.
A component of charge $n$ acquires a factor $e^{-sn}$ in its squared
norm. The even branch contains the vacuum. The odd branch starts at
charge one. The extra evolution suppresses the odd branch more strongly,
as the exact norm factors show (Appendix~\ref{app:sel5}),
\[
 z_\pm(s)=\langle\psi_\pm|e^{-sJ_L}|\psi_\pm\rangle,
 \qquad z_+(s)>z_-(s)\quad(s>0).
\]

Compare one and two copies of this \emph{same lengthened preparation}.
Suppose we sum over the common branch first and divide by the total
norm at each copy number. Each copy then contributes a factor $z_\pm$,
even when we measure nothing on it. The probability $p_r$ of seeing
even parity on the first of $r$ copies obeys
\[
 \frac{p_r}{1-p_r}
 =\frac{p}{1-p}\left(\frac{z_+(s)}{z_-(s)}\right)^r .
\]
For example, if both branches start with equal weight and the norm ratio is two,
the probability rises from $2/3$ with one copy to $4/5$ with two.
Since parity takes the values $+1$ and $-1$, this prescription gives
\begin{equation}\label{eq:lengthdefect}
 \langle P\,\id\rangle_{2,s}-\langle P\rangle_{1,s}
 =2(p_2-p_1)>0 .
\end{equation}

The problem is the repeated change of weights. The conjecture allows
the probabilities to change when the preparation is lengthened.
Once that length is fixed, the probabilities must be the same for
every number of copies. One consistent procedure is to normalize
each branch separately and choose a branch once for all copies.
Which normalization follows from gravitational sewing is an open
question.

\paragraph{A general test.}
There is a simple way to predict the size of this effect for a weak
perturbation. Multiply the ket and bra of every copy by
$(\id+tB)^{1/2}$ for a bounded self-adjoint $B$ and small real $t$.
With the same prescription of normalizing after summing over states,
the initial rate of change of the discrepancy is
\begin{equation}\label{eq:sourceobstruction}
 \left.\frac{\mathrm d}{\mathrm dt}
 \big[\langle A\,\id\rangle_{2,t}-\langle A\rangle_{1,t}\big]
 \right|_{t=0}
 =\langle A\,B\rangle_2-\langle A\rangle_1\langle B\rangle_1 .
\end{equation}
For $A=B$ this is precisely the variance of the state means.
Thus the very fluctuations that the replica measurement is meant to
detect can make this normalization fail. Appendix~\ref{app:checks}
derives the identity and gives a finite version of the test.

\subsection{An explicit check in JT gravity}\label{sec:thermshift}

A thermal trace makes the issue particularly transparent.
Inserting the identity leaves $\Tr e^{-bH}$ in the path integral.
In gravity this is a boundary circle of length $b$.
Omitting the circle altogether is a different operation.

Take the path integrals $Z_1$ and $Z_2$ with one and two thermal
circles, including disconnected fillings. Increase the length of
the first circle by $u>0$, which inserts $e^{-uH}$ in that trace.
Leave the other circle untouched. Normalizing each path integral by
its value before the insertion gives two predictions,
\[
 R_1=\frac{Z_1(b+u)}{Z_1(b)},\qquad
 R_2=\frac{Z_2(b+u,b)}{Z_2(b,b)} .
\]
For two disconnected disks the second disk cancels between numerator
and denominator, giving
$R_2=R_1$. The first connected geometry, the double trumpet,
joins the circles. Using the amplitudes of Saad, Shenker and Stanford
\cite[Eqs.~(122), (134)--(135)]{SSS}, we find for fixed $b,u>0$
\[
 R_2-R_1=e^{-2S_0}\,\Delta(b,u)+O(e^{-4S_0}),
 \qquad \Delta(b,u)>0 .
\]
Here $e^{S_0}$ is the topological weight of a disk.
Appendix~\ref{app:thermal} gives the coefficient and its sign.

The extra circle changes the result at the first connected order.
At leading order the two ratios agree. This calculation tests a way
of normalizing gravitational path integrals. It leaves the proposed
leading law for a fixed boundary preparation open.

\clearpage
\section{What remains to be computed in gravity}\label{sec:outlook}

The microscopic preparation determines which limits can occur.
The examples below show how different physical prescriptions assign
probabilities to those limits.

\begin{center}
\small\renewcommand{\arraystretch}{1.28}
\begin{tabularx}{\linewidth}{@{}>{\raggedright\arraybackslash}p{.21\linewidth}>{\raggedright\arraybackslash}p{.35\linewidth}>{\raggedright\arraybackslash}X@{}}
\toprule
Preparation & What the sequence determines & What determines the weights\\
\midrule
Ising ferromagnet & One mixed local limit for periodic boxes. Both signs recur for a frozen random boundary. & Counting consecutive sizes gives half the frequency to each sign in the frozen case.\\
Fixed-charge ellipse & One limiting shape state with a uniform internal angle. & A point mass on that state is forced.\\
Moving ellipse & Every sharp orientation occurs. & Logarithmic rank sampling gives a uniform axis. Shift invariance alone permits any law.\\
Determinant with $P_+$ & Even and odd exterior states with a common intermediate annulus. & A bulk value of $\langle P\rangle_1$ would fix $p$. The replica rule predicts $\langle P\,P\rangle_2=1$.\\
Transported dye & A continuum of limiting readings survives on the grid $1/N$. & Both the choice of stirring scale and the sampling of diffusivities within that scale matter.\\
\bottomrule
\end{tabularx}
\end{center}

\paragraph{A two-copy test with no adjustable weight.}
Suppose a one-copy calculation gives a uniformly oriented ellipse.
Does a second copy have the same orientation? The normalized
quadrupoles $A,B$ of Section~\ref{llm:move} measure the cosine
and sine of twice the angle. Their combination
$\langle A\,A\rangle_2+\langle B\,B\rangle_2$ measures the mean
cosine of twice the relative angle. The conjecture predicts one
for the moving ellipse and zero for the fixed-charge ellipse.

A bulk calculation must implement the same preparation on both copies,
including the phases in \eqref{llm:xi} for the moving ellipse, and
use the same boundary conditions and sewing rule in the numerator
and the norm. For the determinant preparation, charge fixes the
relative phase of the two twists. The common Lorentzian annulus
leaves the Euclidean saddles and their weights undetermined.

\paragraph{From moments to a law.}
Even a successful two-copy test would leave the higher moments open.
If the gravitational amplitudes define positive, normalized states
at every copy number, are symmetric under exchange of copies and
are unchanged by adding an unobserved copy, the quantum de Finetti
theorem gives a unique probability law. Theorem~\ref{thm:support}
then tests whether that law assigns all its weight to accessible
limits. Can gravity determine these probabilities directly, without
a separate prescription for sampling ranks?

\section*{Acknowledgments}
The author thanks Hong Liu and Edward Witten for introducing the factorization puzzle and for illuminating discussions. The author thanks Mingxuan Liu for discussions that helped shape this work. The hospitality of the Morningside Center of Mathematics, Chinese Academy of Sciences, is gratefully acknowledged.

\paragraph{Use of generative AI.}
Generative AI tools assisted with drafting, exposition, mathematical checks and reference searches. The author is responsible for the arguments, interpretations and references.

\clearpage
\appendix
\setlength{\parskip}{2.5pt plus .5pt minus .5pt}
\linespread{.96}\normalsize
\setlength{\abovedisplayskip}{6.2pt plus 2pt minus 2pt}\setlength{\belowdisplayskip}{6.2pt plus 2pt minus 2pt}
\section{A wave packet with a moving center}\label{app:movingpacket}

\paragraph{Which centers can occur?}
The wave packet of Section~\ref{sec:intro} narrows while its center
$q_h=\sin(\log(1/h))$ moves. To compute what a fixed phase-space probe
sees, write its expectation as a Gaussian integral. Substitution of the
packet into the Weyl quantization formula gives
\[
 \langle u_h,a^w(x,hD)u_h\rangle
 =\frac1{\pi h}\int_{\R^2}a(x,\xi)
   e^{-[(x-q_h)^2+(\xi-\xi_0)^2]/h}\,dx\,d\xi
 =a(q_h,\xi_0)+O_a(h).
\]
The linear terms in the Taylor expansion integrate to zero, and both
variances equal $h/2$. The error is uniform in the center.
Thus $q_{h_j}\to q$ gives the defect measure $\delta_{(q,\xi_0)}$.
Every sequence has a subsequence on which the centers converge,
and every $q=\sin\theta$ occurs along $h_j=e^{-(2\pi j+\theta)}$.

The same centers occur on the grid $h=1/N$. Round $e^{2\pi j+\theta}$
to the nearest integer $N_j$. The rounding error $\varepsilon_j$ has
magnitude at most $1/2$, so
\[
 \log N_j=2\pi j+\theta+
 \log\bigl(1+\varepsilon_j e^{-2\pi j-\theta}\bigr)
 =2\pi j+\theta+O(e^{-2\pi j}).
\]
In particular, $\sin(\log N_j)\to q$.

\paragraph{What selects the arcsine law?}
A change of scale $h\mapsto ch$ translates $t=\log(1/h)$ by $-\log c$.
If the limiting distribution of $t$ modulo $2\pi$ is invariant under
every such change, it must be uniform. Indeed, averaging any continuous
periodic test function over all translations replaces it by its mean
over one period without changing its expectation.

One way to realize this symmetry is to sample $t$ uniformly on $[0,T]$
and let $T$ grow. For every continuous $F$ on $[-1,1]$, periodicity gives
\begin{equation}\label{eq:packet-arcsine}
 \lim_{T\to\infty}\frac1T\int_0^T F(\sin t)\,dt
 =\frac1{2\pi}\int_0^{2\pi}F(\sin t)\,dt
 =\int_{-1}^1 F(q)\frac{dq}{\pi\sqrt{1-q^2}}.
\end{equation}
Each interior point is visited twice per period at speed
$|dq/dt|=\sqrt{1-q^2}$. The center spends more time near the turning
points, which accounts for the peaks in the arcsine density.

\paragraph{Giving equal weight to equal distances.}
Weighting the phase by speed compensates for the slower motion near
the endpoints. This gives a uniform distribution of centers,
\[
 \frac14\int_0^{2\pi}F(\sin t)|\cos t|\,dt
 =\frac12\int_{-1}^1 F(q)\,dq.
\]
Both laws give mean position zero. The second moment is $1/2$ for
the arcsine law and $1/3$ for the uniform law.

On the integer grid both choices have a direct implementation,
\[
 \lim_{M\to\infty}
 \frac{\sum_{N=1}^M w(\log N)F(\sin\log N)/N}
      {\sum_{N=1}^M w(\log N)/N}
 =
 \frac{\int_0^{2\pi}w(t)F(\sin t)\,dt}{\int_0^{2\pi}w(t)\,dt},
 \qquad w(t)=1\ \text{or}\ |\cos t|.
\]
Indeed, the interval from $\log N$ to $\log(N+1)$ has length
$1/N+O(N^{-2})$. The errors in replacing these lengths by $1/N$ are
summable. Uniform continuity makes the error from evaluating at the left
endpoints $o(\log M)$, while the denominator grows proportionally to
$\log M$.

\section{Empirical measures and subsequential limits}\label{app:metastate}

Section~\ref{spin:windows} involves two different choices of subsequence.
One follows individual samples of increasing size to find a limiting
Gibbs state. The other follows the frequencies of visits to different
states as more sizes are included in the record.

Fix a sequence $\rho_j$ in a compact metric space $\mathcal S$. For
the spin system, $\rho_j=\rho_{J,L_j}$, and $\mathcal S$ is the space of
probability measures on $\{\pm1\}^{\Z^d}$ with local convergence.
Write
\[
 K=\{\Gamma:\rho_{j_k}\to\Gamma\text{ for some }j_k\to\infty\},
 \qquad
 \kappa_M=\frac1M\sum_{j=1}^M\delta_{\rho_j}.
\]
Probability measures on a compact metric space themselves form a compact
metrizable space under weak convergence. Thus
$\kappa_{M_k}\rightharpoonup\kappa$ along some sequence of cutoffs.
Each average still includes \emph{all} the original terms up to $M_k$.

\paragraph{Which states can receive weight?}
Every such limiting measure satisfies
\begin{equation}\label{app:metasupport}
 \operatorname{supp}\kappa\subseteq K .
\end{equation}
If $\Gamma\notin K$, some open neighborhood $U$ of $\Gamma$ contains
only finitely many terms. Otherwise one could choose successively later
terms within distance $1/k$ of $\Gamma$ and obtain a subsequence
converging to it. Since $U$ is open, the Portmanteau theorem gives
\[
 \kappa(U)\leq\liminf_{k\to\infty}\kappa_{M_k}(U)
 =\liminf_{k\to\infty}
 \frac{\#\{j\leq M_k:\rho_j\in U\}}{M_k}=0 .
\]
Hence $\Gamma$ lies outside the support.

The inclusion may be strict. Suppose $\rho_j=\Gamma_1$ at perfect squares
and $\rho_j=\Gamma_2$ otherwise, with $\Gamma_1\ne\Gamma_2$. Both states
recur infinitely often, yet
\[
 \kappa_M=\frac{\lfloor\sqrt M\rfloor}{M}\delta_{\Gamma_1}
 +\left(1-\frac{\lfloor\sqrt M\rfloor}{M}\right)\delta_{\Gamma_2}
 \rightharpoonup\delta_{\Gamma_2}.
\]
An accessible limit can thus receive zero weight, as allowed in
Conjecture~\ref{conj:gpi}.

\paragraph{What does a thermal measurement tell us?}
A local observable $A$ on the spins depends on finitely many sites.
Its mean $\Gamma(A)$ is a finite sum of the values of $A$ times
the corresponding pattern probabilities. It is therefore continuous
under local convergence. Using this function to test weak convergence
of the empirical measures gives
\begin{equation}\label{app:metabarycenter}
 \lim_{k\to\infty}\frac1{M_k}\sum_{j=1}^{M_k}\rho_j(A)
 =\lim_{k\to\infty}\int_{\mathcal S}\Gamma(A)\,d\kappa_{M_k}(\Gamma)
 =\int_K\Gamma(A)\,d\kappa(\Gamma).
\end{equation}
The right side is the expectation in the metastate-averaged state.

For $r$ independent thermal configurations at the same size, the
conditional mean of the product is $\prod_{i=1}^r\rho_j(A_i)$.
Products of continuous functions are continuous, so the same argument
gives
\begin{equation}\label{app:metamoments}
 \lim_{k\to\infty}\frac1{M_k}\sum_{j=1}^{M_k}
       \prod_{i=1}^r\rho_j(A_i)
 =\int_K\prod_{i=1}^r\Gamma(A_i)\,d\kappa(\Gamma).
\end{equation}
Taking $r=2$ gives the common-size experiment in \eqref{spin:rni}.

\paragraph{Do all the moments determine the metastate?}
Yes. Any two distinct spin states disagree on the probability of some
finite pattern. Thus the functions $\Gamma\mapsto\Gamma(A)$ for real
local observables separate states. Their polynomials contain the
constants and are uniformly dense in $C(K,\mathbb R)$ by
Stone--Weierstrass. Agreement of all moments in \eqref{app:metamoments}
therefore implies agreement on every continuous test function, which
determines the probability measure uniquely.
The same proof works for a compact set of quantum states with the
weak-$*$ topology, using self-adjoint observables. This gives the
uniqueness assertion for the law in \eqref{eq:target}.

\section{Subsequences, filters and rank shifts}\label{app:lift}

\paragraph{Why a leading filter is a law on states.}
A filter that reproduces ordinary limits ignores every correction that
tends to zero. To see exactly what remains, let $\mathcal B$ be the
closed unital algebra of bounded scalar sequences generated by the
convergent sequences and the readings $(\omega_N(A))_{N\ge1}$ for
$A\in\A$. It is closed under complex conjugation since
$\overline{\omega_N(A)}=\omega_N(A^*)$. The readings are numbers,
so their products commute even if the operators do not.

Write $c_0$ for the ideal of sequences tending to zero. In
$\mathcal B/c_0$ we identify two sequences whose difference tends
to zero, and write $[f]$ for the class of $f$. For every polynomial
$P$ in finitely many expectations and their conjugates,
\[
 \big\|[(P(\omega_N))_{N\ge1}]\big\|_{\mathcal B/c_0}
 =\limsup_{N\to\infty}|P(\omega_N)|
 =\max_{\eta\in K_\Psi}|P(\eta)|.
\]
The first equality follows by discarding finite prefixes. For the
second, take a subsequence realizing the limsup and then a further
subsequence on which the states converge. Conversely every accessible
state gives a value bounded by the limsup. The polynomials separate
states, so Stone--Weierstrass gives the isometric identification
\begin{equation}\label{eq:quotient}
 \mathcal B/c_0\simeq C(K_\Psi),\qquad
 [(\omega_N(A))_{N\ge1}]\longmapsto(\eta\mapsto\eta(A)).
\end{equation}
A positive linear filter reproducing ordinary limits vanishes on
$c_0$ and takes the value one on the constant one. It therefore
defines a state on $C(K_\Psi)$. Riesz representation gives the
unique probability in \eqref{eq:leadfilter}, and conversely each
probability defines such a filter. If $b_N\to b_\infty$ and
$f\in\mathcal B$, the sequences $bf$ and $b_\infty f$ have the
same class in the quotient.

\paragraph{Free ultrafilters.}
A free ultrafilter $p$ selects a simultaneous limit for every bounded
scalar sequence. Applied to the expectations, it gives a state
$\omega_p$ characterized by
$\{N:|\omega_N(A)-\omega_p(A)|<\epsilon\}\in p$ for each probe $A$
and every $\epsilon>0$. Finite intersections of these sets belong
to $p$ and are infinite. Thus every neighborhood of $\omega_p$
contains arbitrarily late terms. Metrizability gives a subsequence
converging to $\omega_p$. Conversely the tails of any convergent
subsequence generate a filter that extends to a free ultrafilter
with the same limit. Hence
\[
 \left\{\lim_{N\to p}\omega_N:p\ \text{free}\right\}=K_\Psi
 =\left\{\lim_{j\to\infty}\omega_{N_j}:(\omega_{N_j})\
          \text{converges}\right\}.
\]

Every probability on $K_\Psi$ lifts to a regular Borel probability
on the space $\mathbb N^*=\beta\mathbb N\setminus\mathbb N$ of free
ultrafilters. Indeed, the surjection $q:p\mapsto\omega_p$ is continuous
because each bounded sequence extends continuously to the
Stone--\v{C}ech compactification $\beta\mathbb N$. Pullback by $q$
embeds $C(K_\Psi)$ as a unital $C^*$-subalgebra of $C(\mathbb N^*)$.
Extend the integration functional from this subalgebra by the state
extension theorem and apply Riesz representation. Pushing the resulting
measure forward by $q$ recovers the original law. Since scalar
ultralimits preserve products, using one common $p$ for all factors
and integrating gives the same moments.

\paragraph{Can one prescribe the weights by selecting ranks?}
For any probability on $K_\Psi$, choose $\eta_j$ with that empirical
limit. Independent draws suffice by the strong law on a countable
dense subset of $C(K_\Psi)$. Choose $N_j>N_{j-1}$ with
$d(\omega_{N_j},\eta_j)<1/j$ in a metric for weak-$*$ convergence.
Uniform continuity gives the same empirical law for the selected ranks.

\paragraph{Shift invariance for a slowly moving angle.}\label{app:sel6}
Choose $N_j$ along which the phase tends to a given angle modulo
$2\pi$. Over $L_j=\lfloor\sqrt{N_j}\rfloor$ consecutive ranks the
phase changes by at most $2|\gamma|/\sqrt{N_j}$ since
$\log(1+k/N_j)\le k/N_j$ for $0\le k<L_j$. The block average of
every continuous function of the phase therefore tends to its value
at the chosen angle. Shifting the block by one changes the average
of a bounded sequence $f$ by at most $2\|f\|_\infty/L_j$. Any weak-$*$
cluster point of these averages on $\ell^\infty$ is a shift-invariant
mean giving the chosen point mass. The restrictions of all such
invariant means to functions of the phase form a compact convex set.
It contains all point masses and hence every probability on the circle.

\clearpage
\linespread{1}\normalsize
\setlength{\parskip}{4pt plus .5pt minus .5pt}

\section{The shape measurements and their limiting laws}\label{app:llm}

\subsection{From individual fermions to the whole droplet}\label{app:fls}

The FLS theorem describes measurements on a fixed number of distinct
fermions. Our observables average over the entire sea. To relate the
two, note that a fixed number of draws from $N$ particles will rarely
pick the same particle twice.

Write $P_z=\pr{z;N}$ as in \eqref{llm:antiwick}. Its insertion on
particle coordinate $i$ is denoted by $P_z^{(i)}$. In the Gaussian
convention of \cite[Thm.~2.1]{llmFLS}, the $s$-particle Husimi density
and its mass are
\[
 m_N^{(s)}(z_1,\ldots,z_s)=
 \frac{N!}{(N-s)!}\left\langle P_{z_1}^{(1)}\cdots P_{z_s}^{(s)}\right\rangle ,
 \qquad \int m_N^{(s)}\,d\nu^{\otimes s}=\frac{N!}{N^s(N-s)!}.
\]
Along a common subsequence for all fixed $s$, FLS give weak convergence
against compactly supported continuous tests to the density
$\int u(z_1)\cdots u(z_s)\,d\mathcal P(u)$, where $\mathcal P$ is a
probability on $\mathcal U=\{0\le u\le1,\ u(1)\le1\}$.

\begin{proof}[Proof of Proposition~\ref{llm:fls}]
Expanding $\prod_{j=1}^s Q_N(a_j)$ gives $N^s$ terms indexed by
$(i_1,\ldots,i_s)$. Distinct indices give identical expectations
by permutation symmetry. By \eqref{llm:antiwick} their total
contribution, including the factor $N^{-s}$, is
\[
 \int \prod_{j=1}^s a_j(z_j)\,m_N^{(s)}(z_1,\ldots,z_s)\prod_jd\nu(z_j).
\]
For any pair $j<k$, there are $N^{s-1}$ choices with $i_j=i_k$.
The contribution of all terms with repetitions is therefore at most
$\binom{s}{2}N^{-1}\prod_j\|a_j\|_\infty$ in absolute value.
This proves \eqref{llm:words} by FLS and uniform approximation for
$C_0$ symbols.

The measures $u\,d\nu$ form a compact space in the vague topology.
Indeed, they are subprobabilities satisfying the closed bound
$u\,d\nu\le d\nu$. Polynomials in $u(a)$ contain constants, separate
points and are closed under conjugation. Stone--Weierstrass gives
uniqueness of the law.

Finally, let $\chi_R$ be a radial cutoff equal to one for $|w|^2\le R$
and zero for $|w|^2\ge2R$, increasing to one as $R\to\infty$.
The expected mass outside the cutoff is at most
$\langle Q_N(|w|^2)\rangle/R$. A uniform moment bound thus gives
$\int u(1)\,d\mathcal P=1$, which forces mass one almost surely.
\end{proof}

\paragraph{The annulus.}
For a Slater determinant $F$ with occupied projector $P$ and a real
symbol $a$, set $T=T_N(a)$. Acting with $NQ_N(a)$ and subtracting the
mean leaves orthogonal states obtained by moving one fermion to an
empty level. Exclusion forbids moves into another occupied level.
Thus
\begin{equation}\label{llm:slatervar}
 \Var_F Q_N(a)=\frac1{N^2}\sum_{n\ {\rm occupied}}\sum_{m\ {\rm empty}}
 |\bra m T\ket n|^2
 =\frac1{N^2}\Tr[PT(1-P)T]\le \frac{\|a\|_\infty^2}{N}.
\end{equation}
In level $n$, write $w=\sqrt{t}\,e^{i\phi}$. Equation~\eqref{llm:antiwick}
gives a uniform angle and radial density
\[
 p_{n,N}(t)=\frac{Ne^{-Nt}(Nt)^n}{n!},\qquad
 \E t=\frac{n+1}N,\qquad \Var t=\frac{n+1}{N^2}.
\]
For the square diagram $B$ the levels $N\le n<2N$ are occupied.
The concentration near $t=n/N$ is uniform over these levels, so
their average tends by Riemann sums to $\int_{1\le|w|^2<2} a\,d\nu$.
The vanishing variance for a countable dense family of tests fixes the
whole filling.

\subsection{Why the fixed-charge droplet is an ellipse}\label{app:ellipse}

\begin{proof}[Proof of Proposition~\ref{llm:ellipse}]
The charge determines the radial moment. We first compute the
quadrupole fluctuation, then show why this forces the droplet to be
elliptical.

\emph{Charge ladder.}
Set $\Omega=\Omega_N$, $k=k_N$, $b=N^2/2$ and
$K_0=\tfrac12\sum_i(\hat n_i+1/2)$. Lowering an occupied level by two
either annihilates it or lands in another occupied level. Hence
\[
 [K_-,K_+]=2K_0,\quad [K_0,K_\pm]=\pm K_\pm,\quad
 K_-\Omega=0,\quad 2K_0\Omega=b\Omega .
\]
Commuting $K_-$ through powers of $K_+$ gives the normalized states
\[
 \ket j=\frac{K_+^j\Omega}{\sqrt{j!(b)_j}},\qquad
 K_+\ket j=\sqrt{(j+1)(b+j)}\ket{j+1},\qquad
 (b)_j=\prod_{a=0}^{j-1}(b+a).
\]
Since $\Tr Z^2$ acts as $2K_+$, we have $\Psi_N=\ket k$.
Integrating \eqref{llm:antiwick} gives $T_N(w^2)=c^2/N$, so that
$Q_N(w^2)=K_-/b$ and $Q_N(\bar w^2)=K_+/b$. Thus
\begin{equation}\label{llm:second}
 Q_N(|w|^2)\ket k=\left(\tfrac12+\tfrac{k}{b}+\tfrac1{2N}\right)\ket k,
 \qquad \|Q_N(\bar w^2)\ket k\|^2
 =\frac{(k+1)(b+k)}{b^2}\longrightarrow q^2 .
\end{equation}

\emph{Controlling distant fermions.}
A few fermions far from the origin could affect the quadrupole
without changing any fixed compactly supported test. To rule this out,
we bound $\langle j|Q_N(|w|^8)|j\rangle$ uniformly for $j\le Cb$,
for each fixed $C$.

Use the squeezed sea as a generating function. For $t=\tanh^2 s$,
$s\ge0$, the ladder relations give
\begin{equation}\label{llm:seed}
 e^{s(K_+-K_-)}\Omega=(1-t)^{b/2}
     \sum_{j\ge0}\sqrt{(b)_j/j!}\,t^{j/2}\ket j .
\end{equation}
This follows by differentiation and the initial value at $s=0$.
The expectation of $Q_N(|w|^8)$ in this vector is a polynomial
$\sum_{\ell=0}^4 c_{\ell,N}v^\ell$ in $v=t/(1-t)$ with uniformly
bounded coefficients. Indeed,
$T_N(|w|^8)=N^{-4}\prod_{a=1}^4(\hat n+a)$, and conjugation by
the squeeze replaces $\hat n$ by
\[
 (1+2v)\hat n+v+\sqrt{v(1+v)}\big((c^\dagger)^2+c^2\big).
\]
In each diagonal matrix element the numbers of up and down steps
agree, so the square roots pair up. All intermediate levels are at
most $N+8$ and each of the four factors contributes at most order
$N$ to each coefficient before division by $N^4$.

The radial observable preserves charge, so only diagonal terms
in \eqref{llm:seed} enter its expectation. Dividing by $(1-t)^b$
and comparing coefficients of $t^j$ yields
\[
 \langle j|Q_N(|w|^8)|j\rangle
 =\sum_{\ell=0}^4 c_{\ell,N}
     \frac{j(j-1)\cdots(j-\ell+1)}{(b)_\ell},
\]
where the empty product is one. This gives the claimed bound.

For $f=|w|^2,w^2,\bar w^2$, the coherent-state measurement satisfies
\[
 \|Q_N((1-\chi_R)f)\ket k\|^2
 \le \langle k|Q_N(|(1-\chi_R)f|^2)|k\rangle
 \le R^{-2}\langle k|Q_N(|w|^8)|k\rangle .
\]
The first inequality is Cauchy--Schwarz for a normalized positive
operator-valued measure, applied first with bounded cutoffs.
Monotone approximation passes the integrated eighth moment bound
to $\mathcal P$. The same tail estimate then holds classically by
Cauchy--Schwarz for each filling of mass one. Thus in first and
second moments we may take $N\to\infty$ at fixed cutoff and then
$R\to\infty$. Applied to \eqref{llm:second}, this yields
\[
 m_{\rm rad}=\tfrac12+\lambda\quad\text{almost surely},
 \qquad \int|M_2|^2\,d\mathcal P=q^2.
\]

\emph{Equality in the exclusion bound.}
For any filling of mass one and finite second moment,
$M=\int zz^{\mathsf T}u\,d\nu$ is positive definite, since an
absolutely continuous probability cannot be supported on a line.
The area-preserving map $S=(\det M)^{1/4}M^{-1/2}$ makes the moment
matrix of $v(z)=u(S^{-1}z)$ equal to $\sqrt{\det M}\,\id$.
Moving mass out of the filled disk can only raise the radial moment,
\[
 0\le\int (|w|^2-1)(v-\id_{\{|w|\le1\}})\,d\nu
 =m_{\rm rad}(v)-\tfrac12=\sqrt{\det M}-\tfrac12 .
\]
The integrand is nonnegative on each side of the circle.
Equality requires the disk almost everywhere. Undoing $S$ gives
precisely the centered ellipses. For the law at hand,
$\int\det M\,d\mathcal P=(1/2+\lambda)^2-q^2=1/4$,
so equality holds almost surely.

The radial moment fixes the semiaxes since their product is one.
For $R_\theta w=e^{i\theta}w$, the coherent states give
$e^{-i\theta J}Q_N(a)e^{i\theta J}=Q_N(a\circ R_\theta)$.
A charge eigenvector changes only by a phase. Rotating all the
symbols together therefore preserves every moment of the law.
Uniqueness implies rotation invariance and hence a uniform axis.
Every subsequence has a further subsequence with this same law,
which proves convergence of the full sequence.
\end{proof}

\subsection{A charge-dependent phase and the moving axis}\label{app:phase}

Now the charge fluctuates. In \eqref{llm:seed} set
$t=\tanh^2r=\lambda/(1+\lambda)$. The probability of charge $J=2j$
in $\Xi_N$ is $p_j=(1-t)^b(b)_j t^j/j!$. The generating function
$[(1-t)/(1-tz)]^b$ gives mean $\lambda b$ and variance $bq^2$
for $j$. The quadrupole connects adjacent terms. Using
$p_{j+1}/p_j=t(b+j)/(j+1)$ gives
\begin{align*}
 \langle K_-/b\rangle_{\Xi_N}
 &=\sum_{j\ge0}\sqrt{p_jp_{j+1}}\,
   \frac{\sqrt{(j+1)(b+j)}}{b}\,e^{i\gamma[f(j+1)-f(j)]}\\
 &=\sqrt t\,\E\!\left[(1+j/b)e^{i\gamma[f(j+1)-f(j)]}\right]
   =q e^{i\varphi_N}+o(1),\\
 \langle K_+K_-/b^2\rangle_{\Xi_N}
 &=\E[j(b+j-1)/b^2]=q^2+\lambda^2/b .
\end{align*}
Indeed $j/b\to\lambda$ in mean square and
$f(j+1)-f(j)=1+\log j+O(j^{-1})$ for $j\ge1$.
Hence $\gamma[f(j+1)-f(j)]-\varphi_N$ tends to zero in probability.
The exponential has modulus one and the prefactor is bounded in $L^2$.
The squared error in \eqref{llm:locking} is therefore
\[
 \langle K_+K_-/b^2\rangle_{\Xi_N}
 -2q\Re\!\left(e^{-i\varphi_N}\langle K_-/b\rangle_{\Xi_N}\right)+q^2=o(1).
\]

The phase commutes with radial measurements, so the eighth moment
bound for the squeezed sea still applies. By \eqref{llm:energy},
\[
 \left\|\big(Q_N(|w|^2)-\tfrac12-\lambda\big)\Xi_N\right\|^2
 =q^2/b+1/(4N^2)\longrightarrow 0 .
\]
Along $\varphi_N\to\varphi$ modulo $2\pi$, the same cutoff argument gives
\[
 \int \left[(m_{\rm rad}-\tfrac12-\lambda)^2+
           |M_2-qe^{i\varphi}|^2\right]d\mathcal P=0 .
\]
Equality in \eqref{llm:det} therefore fixes the ellipse $D_{\varphi/2}$.
Every angle is accessible. Rounding
$\exp[(\varphi-\varphi_1+2\pi m)/(2\gamma)]$ to the nearest integer
changes the phase by $o(1)$ as $m\to\operatorname{sgn}(\gamma)\infty$.

\clearpage
\section{Uniform control of the determinant preparation}\label{app:detbounds}

\paragraph{Exterior states.}
The preparation is restricted to the holomorphic single-scalar
sector at each rank. To prove Theorem~\ref{thm:det} it remains to show
that diagrams growing with $N$ cannot upset the fixed-diagram limit.

Pad $R$ with zero rows. The logarithm of each factor in row $i$ of
\eqref{eq:gN} is at most $h_i=\log(1+N/(N-i+1))$.
Since $R_i$ decreases and $h_i$ increases, the rearrangement inequality
gives
\[
 \log g_N(R)\le \sum_i R_i h_i\le \frac nN\sum_i h_i
   =\frac nN\log\binom{2N}{N}\le n\log 4 .
\]
The squared norm at level $n$ is bounded by $p(n)(16e^{-2a})^n$,
where $p(n)$ counts partitions. This remains summable after
multiplication by any fixed power of $n$, since $16e^{-2a}<1$ and
$\Zc$ converges in the unit disk. The even vacuum coefficient is one
and the odd one-box coefficient is $2e^{-a}$. Dominated convergence
now proves \eqref{eq:tworays} after normalization and gives all fixed
charge moments. Omitting the projector includes both parities and
gives a single limit.

\paragraph{Which state describes the intermediate droplet?}
Insert a bounded probe between the determinants on the ket side of
the norm in \eqref{eq:open}. Put the probe just after the intermediate
projection. The bra is diagonal, so contracting the exterior indices
forces the incoming and outgoing diagram to agree. Only diagonal
matrix elements in $\ket{B+R}$ remain, with probabilities proportional
to the squared coefficients of \eqref{eq:gN}.

For a real $a_0\in C_0(\R^2)$, Appendix~\ref{app:fls} gives
\[
 |\langle Q_N(a_0)\rangle_{B+R}-\langle Q_N(a_0)\rangle_B|
 \le\frac{2n}{N}\|a_0\|_\infty,\qquad
 \Var_{B+R}Q_N(a_0)\le\frac{\|a_0\|_\infty^2}{N}.
\]
At most $n$ occupied levels change. Averaging the squared error
about the square's mean thus gives at most
$\|a_0\|_\infty^2(N^{-1}+4\E[n^2]N^{-2})$, which tends to zero.
The square has the annular limit $1\le |w|^2<2$ by
\eqref{llm:slatervar} and the level average in Appendix~\ref{app:fls}.
Cauchy--Schwarz and the uniform operator bounds extend the same
conclusion to fixed products.

\paragraph{A detector insensitive to the trace oscillator.}\label{app:traceless}
The lightest odd state excites the free $U(1)$ oscillator.
Write $Z=(\Tr Z)\id/N+Z_0$. On the left, project onto the vacuum
of the traceless sector $Z_0$ and act as the identity on the trace
oscillator. This is an additional probe on the full two-sided space.

At each fixed allowed charge $n$, the left density matrix becomes
$x^n/\Zc_\pm(x)$ times the identity on that level in the limit,
because all diagrams have the same limiting amplitude. Exactly
one line, spanned by $(\Tr Z)^n\ket0$, has no traceless excitations.
The uniform tail bound allows us to sum over levels, giving the even
and odd vacuum probabilities
\begin{equation}\label{eq:traceblind}
 \frac{1}{(1-x^2)\Zc_+(x)}
 \qquad\text{and}\qquad
 \frac{x}{(1-x^2)\Zc_-(x)} .
\end{equation}
The first exceeds the second. The coefficient of $x^{2m+1}$ in
$\Zc_-(x)-x\Zc_+(x)$ is $p(2m+1)-p(2m)\ge0$ by adjoining a part of
size one. The inequality is strict already at $m=1$.

\clearpage
\linespread{.96}\normalsize
\setlength{\parskip}{2.5pt plus .5pt minus .5pt}
\setlength{\abovedisplayskip}{6.2pt plus 2pt minus 2pt}\setlength{\belowdisplayskip}{6.2pt plus 2pt minus 2pt}

\section{Transport, scale sampling and Mellin coefficients}\label{app:transport}

\subsection{The set of accessible trajectories}\label{app:cont10}

\begin{proof}[Proof of Proposition~\ref{pr:cont}]
We first bound the change in the whole pattern when the diffusivity
changes. Let $w=\theta^\kappa-\theta^\eta$. Its equation has
diffusivity $\kappa$ and source $(\kappa-\eta)\Delta\theta^\eta$.
Pairing with $w$ and using incompressibility gives
\[
 \frac{d}{dt}\|w\|_2^2+\kappa\|\nabla w\|_2^2
 \le\frac{(\kappa-\eta)^2}{\kappa}\|\nabla\theta^\eta\|_2^2 .
\]
Since $w(0)=0$, the energy identity \eqref{e:energy10} yields
\begin{equation}\label{e:logbound}
 \sup_{t\le1}\|\theta^\kappa(t)-\theta^\eta(t)\|_2^2
 \le \frac{(\kappa-\eta)^2}{2\kappa\eta}\|f\|_2^2 .
\end{equation}

For $0<\kappa\le1$, the solutions are bounded by $\|f\|_2$ in
$L^\infty_tL^2_x$. For a smooth $g$ the time derivative of
$\int g\theta^\kappa\dd x$ is bounded by
$\|f\|_2(\|u\|_\infty\|\nabla g\|_2+\|\Delta g\|_2)$.
Arzel\`a--Ascoli and diagonal extraction on a countable dense
family of smooth detectors give uniform convergence of their
readings along a subsequence. The bound extends convergence to
all $L^2$ detectors, giving compact metrizable closure $\mathcal X$
in $C([0,1],L^2_{\rm weak})$. When $\kappa\to0$, each limit solves
the transport equation. Indeed, in the weak formulation we can
approximate $u\cdot\nabla\varphi$ by simple functions in $L^1_tL^2_x$,
and the diffusion term vanishes after moving both derivatives onto
the smooth test function $\varphi$.

By \eqref{e:logbound}, the map $\kappa\mapsto\theta^\kappa$ is
continuous for positive $\kappa$. Thus $K_f$ is the nested
intersection of the compact connected closures of the images of
$(0,\delta]$ as $\delta\downarrow0$. For
$\kappa_{N+1}\le\kappa\le\kappa_N$ the ratio $\kappa/\kappa_N$
tends uniformly to one. Equation~\eqref{e:logbound} therefore
allows replacement of $\kappa$ by $\kappa_N$ in any such limit.
\end{proof}

\subsection{Sampling a band of diffusivities}\label{app:bands10}

Using the parameters $\Lambda>1$, $q>1$ and $\beta>0$ of Armstrong
and Vicol \cite[Eqs.~(2.8), (3.43)]{AV}, we denote the reference
diffusivity at scale $m\ge1$ by $b_m$ and set
\[
 \varepsilon_m^{-1}=\left\lceil\Lambda^{q^m/(q-1)}\right\rceil,\qquad
 b_m=\varepsilon_m^{2\beta/(q+1)},\qquad
 C=\frac{2\beta\log\Lambda}{(q+1)(q-1)} .
\]
This gives \eqref{e:super10}. Our comparison band consists of
$\kappa=b_m r$ with $c\le r\le d$ for fixed $0<c<d$.
By \cite[Eq.~(5.122)]{AV},
\[
 \frac{\kappa_m^{(i)}}{b_m}
   =\frac{3}{4\sqrt5}\,\tau_i^{(-1)^m}+o(1),\qquad
 (\tau_1,\tau_2)=(1/2,3/4).
\]
Thus $[c,d]=[1/10,2]$ covers both sequences for all large $m$.
The passage from the truncated velocity to the full flow is
justified in \cite[Eqs.~(5.141)--(5.142)]{AV}.

\paragraph{Weight of the bands.}
In $s=\log(1/\kappa)$ the bands are
$[s_m-\log d,s_m-\log c]$. Discard finitely many early bands
to keep $s>1$. Only $O(\log T)$ bands meet $[1,T]$, each of
width $\log(d/c)$. Thus their normalized length tends to zero.
In $\log s$ each width is $O(1/s_m)$, so even the sum of
all widths is finite. Under the exponential sampling of
\eqref{e:abel10}, the total weight is at most
$C'\epsilon\sum_m\exp(-c'\epsilon q^m)
=O(\epsilon\log(1/\epsilon))$, by splitting at
$q^m\asymp1/\epsilon$. These estimates concern parameter intervals.
A trajectory reached inside them could also be reached elsewhere.

\newpage
\begin{proof}[Proof of \eqref{e:bandtest10}]
Let $\Delta=|L(\Theta_1)-L(\Theta_2)|>0$ and
$l_m(r)=L(\theta^{b_mr})$. By \eqref{e:logbound},
\[
 |l_m(r)-l_m(r')|
 \le\frac{\|g\|_2\|f\|_2}{\sqrt{2}\,c}|r-r'| .
\]
At $r_{i,m}=\kappa_m^{(i)}/b_m$ the two readings eventually
differ by at least $3\Delta/4$. The uniform Lipschitz bound gives
two subintervals of lengths bounded below independently of $m$
on which readings from opposite intervals differ by at least
$\Delta/2$. For independent uniform $r,r'$ on $[c,d]$, the
identity $2\Var_r l_m=\E|l_m(r)-l_m(r')|^2$ now gives the claim.
\end{proof}

The lower bound survives any mixture of these uniform band laws
whose weight escapes to large $m$, by the law of total variance.
The maps $r\mapsto\theta^{b_mr}$ into $\mathcal X$ are
equicontinuous. Along a further subsequence they converge uniformly,
so any limiting band law is obtained by sampling a continuous path
in $K_f$ containing both branches. The argument leaves open the
uniqueness of the path and its law.

\subsection{Integer sampling of the dye and the ellipse}\label{app:grid10}

\begin{corollary}[Rounding the inverse diffusivity]\label{cor:abel}
Let $P_\epsilon$ be probabilities on $(0,1]$ with
$P_\epsilon([\delta,1])\to0$ for each $\delta>0$.
Put $w_{N,\epsilon}=P_\epsilon((1/(N+1),1/N])$. Then
\[
 \int F(\theta^\kappa)\,P_\epsilon(\dd\kappa)-
 \sum_{N\ge1}w_{N,\epsilon} F(\theta^{1/N})\longrightarrow0
 \qquad (F\in C(\mathcal X)).
\]
The two families have the same subsequential laws, all supported
on $K_f$. This includes every fixed product of continuous trajectory
probes.
\end{corollary}
\begin{proof}
On the $N$th interval, \eqref{e:logbound} bounds the distance to
$\theta^{1/N}$ in $L^\infty_tL^2_x$ by $\|f\|_2/(\sqrt2 N)$.
Use uniform continuity of $F$ on $\mathcal X$ and the vanishing
weight of bounded $N$. The distance in $\mathcal X$ from
$\theta^\kappa$ to $K_f$ tends to zero by compactness. Its
expectation therefore tends to zero, which proves support.
\end{proof}

\paragraph{Harmonics of the moving axis.}
For $F(\theta)=e^{2im\theta}$, $m\in\Z\setminus\{0\}$, put
$\xi=2m\gamma$. Compare each summand with its integral over
the next unit interval. The derivatives are $O_\xi(x^{-1})$
and $O_\xi(x^{-2})$, respectively, so
\[
 \frac1M\sum_{N\le M} N^{i\xi}
 =\frac{M^{i\xi}}{1+i\xi}+O_\xi\!\left(\frac{\log M}{M}\right),
 \qquad
 \sum_{N\le M}N^{-1+i\xi}=O_\xi(1).
\]
The first mean keeps rotating. The second sum divided by the
harmonic sum tends to zero. Restoring the constant phase
$e^{im\varphi_1}$ and using uniform approximation by trigonometric
polynomials gives \eqref{e:ellmeans10}. Errors of size $o(1)$
in the protected readings vanish under either mean.

\newpage
\subsection{Logarithmic sampling and the support condition}\label{app:melproof10}

\begin{proof}[Proof of Proposition~\ref{prop:melsupport}]
Sampling $x$ with density $\epsilon x^{-1-\epsilon}$ on $[1,\infty)$
gives a probability law on states by recording $\omega_x$.
Its integrals against the functions
$\eta\mapsto\eta(A_1)\cdots\eta(A_r)$ converge by assumption.
Their linear span contains constants, is closed under complex
conjugation and separates states. By Stone--Weierstrass it is dense
in the continuous functions on the compact state space. Thus every
subsequential limit of the laws is the same probability $\nu_0$.
It suffices here to take probes from a norm-dense unital
$*$-subalgebra. The proof only uses the limits in \eqref{e:abel10}
and works even without meromorphic continuation.

For a bounded product $F$, write $g(t)=F(e^t)$ and $c=c_0[F]$.
Setting $\epsilon=m/T$ and $t=Ty$ in \eqref{e:abel10} gives
\[
 \lim_{T\to\infty}\int_0^\infty e^{-my}g(Ty)\,\mathrm dy
 =\frac{c}{m}, \qquad m=1,2,\ldots .
\]
This is convergence against every test $e^{-my}$ to the integral
against the constant $c$. Their span is dense in $L^1(0,\infty)$.
Indeed, under $z=e^{-y}$, approximating $h(y)$ by $e^{-y}p(e^{-y})$
in that norm amounts to approximating $h(-\log z)/z$ by a polynomial
$p(z)$ in $L^1(0,1)$. Boundedness of $g$ therefore allows the test
$\id_{[0,1]}$. This gives $T^{-1}\int_0^Tg(t)\,\mathrm dt\to c$,
which is \eqref{eq:logsample} with $T=\log R$.
\end{proof}

\paragraph{Integer sampling and support.}
For $D_F(s)=\sum_{N\ge1}N^{s-1}F(N)$ the corresponding leading
limit $\lim_{\epsilon\downarrow0}\epsilon D_F(-\epsilon)$ is equivalent
to the normalized logarithmic sum in Section~\ref{sec:melmain}.
Indeed, apply the preceding argument to $F(\lfloor x\rfloor)$.
The difference between $\int_N^{N+1}x^{-1-\epsilon}\,\mathrm dx$
and $N^{-1-\epsilon}$ is $O(N^{-2})$ uniformly in
$0\le\epsilon\le1$. The converse follows by integration by parts
from $\int_0^Tg(t)\,\mathrm dt=cT+o(T)$, since
\[
 \epsilon\int_0^\infty e^{-\epsilon t}g(t)\,\mathrm dt
 =\epsilon^2\int_0^\infty e^{-\epsilon T}
                \left(\int_0^Tg(t)\,\mathrm dt\right)\mathrm dT\to c.
\]
For any metric $d$ giving the weak-$*$ topology, the function
$\eta\mapsto d(\eta,K_\Psi)$ is continuous, bounded and nonnegative.
Thus \eqref{eq:meltest} is equivalent to
\[
 \lim_{\epsilon\downarrow0}\epsilon\int_1^\infty
 d(\omega_x,K_\Psi)x^{-1-\epsilon}\,\mathrm dx=0.
\]
At integers $d(\omega_N,K_\Psi)\to0$ by compactness, so support
is automatic. If $\omega_x(A)-\omega_{\lfloor x\rfloor}(A)\to0$ for every
bounded probe, the same holds for finite products. Their normalized
averages then agree.

\paragraph{The parity example.}
For $\theta(x)=\pi 3^x$, write
$e^{i\theta(x)}=(i\theta'(x))^{-1}\frac{\mathrm d}{\mathrm dx}e^{i\theta(x)}$.
Integrating by parts for $\Re s<0$ leaves a boundary term at $1$
and an integral with amplitude
$-\frac{\mathrm d}{\mathrm dx}[x^{s-1}/(i\theta'(x))]$.
The latter decays exponentially, locally uniformly in $s$, so the
transform extends to an entire function. The same argument works for
every nonzero multiple of the phase. In particular the cosine has no
residue at zero, and the leading moments exist for every product
on the parity algebra. At integer ranks the alternating harmonic
sum stays bounded, giving zero mean parity after division by
$\sum_{N\le R}1/N$.

\clearpage

\section{Replica normalization and the thermal calculation}\label{app:checks}

\paragraph{Choosing the state once.}\label{sec:delete}
Suppose the path integral admits a positive probability representation
by a random unnormalized vector $v$ \cite{MM}. Write $Z=\|v\|^2$
and assume $0<\E Z<\infty$. The ratio $\E[v^\dagger A v]/\E Z$ is
the average of the normalized expectation $v^\dagger A v/Z$ if we
weight the original distribution by $Z/\E Z$. Drawing $v$ once for
all copies gives
\begin{equation}\label{eq:normsew}
 \langle A_1\cdots A_r\rangle_r
 =\frac{\E\!\left[Z^{1-r}\prod_{j=1}^r(v^\dagger A_j v)\right]}{\E Z}.
\end{equation}
Set the integrand to zero at $Z=0$. Its absolute value is at most
$Z\prod_j\|A_j\|$. Since $v^\dagger\id v=Z$, deleting an unmeasured
copy leaves the answer unchanged. Dividing the mean of the product
of the unnormalized matrix elements by $\E[Z^r]$ would weight the
state by $Z^r$ when that moment exists
\cite[n.~29]{MMObs}, \cite[n.~9 and Sec.~6.8]{MaxBit}.
Microscopic support requires a separate check either way.

\paragraph{The parity inequality.}\label{app:sel5}
In \eqref{eq:tworays} the squared coefficient of a diagram of size $n$
is proportional to $x^n$. Lengthening the interval replaces $x$ by
$xe^{-s}$, so
\[
 z_\pm(s)=\frac{\Zc_\pm(xe^{-s})}{\Zc_\pm(x)} .
\]
For $0<y<1$, $\Zc(-y)/\Zc(y)=\prod_{m\ {\rm odd}}(1-y^m)/(1+y^m)$
decreases strictly. Hence $\Zc_-(y)/\Zc_+(y)$ increases strictly.
Comparing $xe^{-s}$ with $x$ gives $z_+(s)>z_-(s)$ and proves
\eqref{eq:lengthdefect}.

\paragraph{How the covariance enters.}
Suppose the original two-copy state is symmetric with the correct
one-copy marginal. For $X=\id+tB>0$ let $M=X^{1/2}$.
Inserting $M$ on the ket and bra of every copy and then normalizing
at each copy number gives
\begin{equation}\label{eq:deformraw}
 \langle A\rangle_{1,t}=\frac{\langle MAM\rangle_1}{\langle X\rangle_1},
 \qquad
 \langle A\,\id\rangle_{2,t}
     =\frac{\langle (MAM)\,X\rangle_2}{\langle X\,X\rangle_2}.
\end{equation}
The derivative of $MAM$ at zero is $(BA+AB)/2$. It gives the same
contribution to both ratios. The extra copy adds
$\langle A\,B\rangle_2$ to the derivative of the numerator
and $\langle B\rangle_1$ to that of the denominator. Subtraction
gives \eqref{eq:sourceobstruction}. Write
$W(A,B)=\langle A\,B\rangle_2-\langle A\rangle_1\langle B\rangle_1$.

\begin{proposition}[A finite deformation]\label{prop:deformation}
Under the same symmetry and marginal assumptions, take $B=B^*$ bounded. For $t\in\R$ with $|t|\|B\|<1$, put $X=\id+tB$, $M=X^{1/2}$ and $A_t=M^{-1}BM^{-1}$. Under \eqref{eq:deformraw},
\[
 \langle A_t\,\id\rangle_{2,t}-\langle A_t\rangle_{1,t}=\frac{t\,W(B,B)}{\langle X\rangle_1\langle X\,X\rangle_2} .
\]
If the original amplitudes are moments of a law and consistency survives a nonzero such deformation for each $B$ in a countable separating family, that law is a point mass.
\end{proposition}
\begin{proof}
Set $b=\langle B\rangle_1$ and $c=\langle B\,B\rangle_2$. The difference is
\[
 \frac{b+tc}{1+2tb+t^2c}-\frac{b}{1+tb}
 =\frac{t(c-b^2)}{(1+tb)(1+2tb+t^2c)} .
\]
The denominators are positive. For a law, $c-b^2$ is the variance of $\eta(B)$. Vanishing variance on the countable family makes all these readings constant on a common set of full probability, which contains at most one state.
\end{proof}

\paragraph{Two ways a source can change the one-copy state.}\label{sec:resp}
Let $\Pi$ be the initial law, $B=B^*$ bounded and $M_h=e^{hB/2}$
for real $h$. The source sends $\eta$ to
$(T_h\eta)(A)=\eta(M_h A M_h)/\eta(M_h^2)$.
Continuity and the inverse $T_{-h}$ give the new set of limits
$T_hK_\Psi$. The weights may stay fixed or be multiplied once by
$\eta(M_h^2)$ and normalized. Either choice is consistent across copies.

The two choices give different one-copy responses,
\begin{equation}\label{eq:resp}
 \left.\frac{\mathrm d}{\mathrm dh}
 \left[\frac{\langle M_h A M_h\rangle_1}{\langle M_h^2\rangle_1}
       -\int(T_h\eta)(A)\dd\Pi(\eta)\right]\right|_{h=0}
 =W(A,B).
\end{equation}
Indeed the two numerators give the same anticommutator on
differentiation. The denominator subtracts the product of the means
in the first term and the mean of their product in the second.
For $A=B=P$ the source leaves each parity state unchanged, but
reweighting multiplies the even-to-odd odds by $e^{2h}$ and produces
a susceptibility $4p(1-p)$.

\paragraph{What can one-copy responses recover?}
Suppose the weights stay fixed. For bounded self-adjoint $B_j$, insert
$M=(\id+\sum_{j=1}^r t_j B_j)^{1/2}$ on the ket and bra and measure
$M^{-2}$. Since $MM^{-2}M=\id$, the mean is
\[
 R(\mathbf t)=\int\frac{\dd\Pi(\eta)}{1+\sum_jt_j\eta(B_j)},\qquad
 \langle B_1\cdots B_r\rangle_r=
 \frac{(-1)^r}{r!}\left.\partial_{t_1}\cdots\partial_{t_r}
 R(\mathbf t)\right|_{\mathbf t=0}.
\]
For $\sum_j |t_j|\|B_j\|<1$ the geometric series converges uniformly,
which proves the derivative formula. Reweighting once instead gives
$R(\mathbf t)=(1+\sum_j t_j\langle B_j\rangle_1)^{-1}$ and recovers
only products of means.

\paragraph{When can a thermal circle be removed?}
Set $R_1,R_2$ as in Section~\ref{sec:thermshift}.
\begin{proposition}[Thermal consistency on an interval]\label{prop:thermshift}
Let $Z_1$ and $Z_2$ be positive and $C^1$ on an open interval $I$
and on $I^2$, respectively, with $Z_2$ symmetric. If $R_1=R_2$
for every $b,b+u\in I$ with $u\ge0$, then
$Z_2(x,y)=C Z_1(x)Z_1(y)$ on $I^2$ for some constant $C>0$.
\end{proposition}
\begin{proof}
For $R(x,y)=Z_2(x,y)/[Z_1(x)Z_1(y)]$ the hypothesis gives
$R(b+u,b)=R(b,b)$, hence $\partial_1R(b,b)=0$. Symmetry gives
$\partial_2R(b,b)=0$. The diagonal is therefore constant.
The shift relation and symmetry then cover the two halves of $I^2$.
\end{proof}

\paragraph{The thermal amplitudes.}\label{app:thermal}

Use the convention $\alpha=1$ of \cite[Eqs.~(122), (134)--(135)]{SSS} with boundary parameter $\gamma>0$. The disk coefficient and trumpet are
\[
 D(b)=\frac{\gamma^{3/2}}{\sqrt{2\pi}\,b^{3/2}}e^{2\pi^2\gamma/b},\qquad
 Z_{\rm tr}(b,\ell)=\sqrt{\frac{\gamma}{2\pi b}}\,e^{-\gamma\ell^2/(2b)}.
\]
Gluing two trumpets and integrating the length $\ell$ of the common geodesic gives
\[
 C_0(x,y)=\int_0^\infty \ell\,Z_{\rm tr}(x,\ell)Z_{\rm tr}(y,\ell)\dd\ell
         =\frac{\sqrt{xy}}{2\pi(x+y)} .
\]
This contribution to the path integral requires the length integral even though the full classical metric and dilaton equations admit no corresponding saddle \cite[Sec.~3.4.2]{SSS}.

Let $C(x,y)=Z_2(x,y)-Z_1(x)Z_1(y)$. With $x=b+u$, exact subtraction gives
\[
 R_2-R_1=
 \frac{C(x,b)-[Z_1(x)/Z_1(b)]C(b,b)}{Z_1(b)^2+C(b,b)} .
\]
Since $Z_1=e^{S_0}D+O(e^{-S_0})$ and $C=C_0+O(e^{-2S_0})$,
the one-boundary genus-one term cancels at this order.
Putting $z=x/b=1+u/b$ and $C_0(b,b)=1/(4\pi)$ gives
\begin{equation}\label{eq:jtdelete}
 R_2-R_1=e^{-2S_0}\Delta(b,u)+O(e^{-4S_0}),\qquad
 \Delta(b,u)=\frac{1}{4\pi D(b)^2}
 \left[\frac{2\sqrt z}{1+z}-\frac{D(b+u)}{D(b)}\right].
\end{equation}
For $u>0$ we have $z>1$. The exponential in $D$ decreases with
length, so $D(x)/D(b)<z^{-3/2}<z^{-1/2}<2\sqrt z/(1+z)$.
This proves $\Delta(b,u)>0$.

\clearpage
\phantomsection
\end{document}